\documentclass[review,12pt,authoryear]{elsarticle}

\usepackage{amssymb}
\usepackage{amsthm}
\usepackage{amsmath}
\usepackage{mathrsfs}
\usepackage{graphicx}
\usepackage{epstopdf}
\usepackage{float}
\usepackage{caption}
\usepackage{subcaption}
\usepackage{bm}
\usepackage{amssymb} 
\usepackage{extarrows} 
\usepackage{bbm}
\usepackage{mathrsfs}
\usepackage{hyperref}
\usepackage{cleveref}
\usepackage{soul}
\usepackage{accents}
\usepackage{siunitx}
\usepackage{tabu} 
\usepackage{longtable}
\usepackage{xcolor} 
\usepackage{comment} 
\usepackage[margin=2cm]{geometry}
\biboptions{sort&compress} 
\soulregister\citepp7 
\soulregister\citept7 
\soulregister\citepalp7 
\usepackage{upgreek} 
\usepackage[ruled,vlined]{algorithm2e}
\usepackage{hyperref}      

\renewcommand{\sin}[1]{\, \mbox{sin}\left( #1 \right) }
\renewcommand{\cos}[1]{\, \mbox{cos}\left( #1 \right) }

\usepackage{booktabs}
\usepackage{amsmath,bm}
\usepackage[title]{appendix}
\usepackage[makeroom]{cancel}
\usepackage{tikz}
\usepackage{mathtools}
\usepackage{fancyhdr}
\journal{Journal of the Mechanics and Physics of Solids}

\makeatletter
\def\@author#1{\g@addto@macro\elsauthors{\normalsize%
    \def\baselinestretch{1}%
    \upshape\authorsep#1\unskip\textsuperscript{%
      \ifx\@fnmark\@empty\else\unskip\sep\@fnmark\let\sep=,\fi
      \ifx\@corref\@empty\else\unskip\sep\@corref\let\sep=,\fi
      }%
    \def\authorsep{\unskip,\space}%
    \global\let\@fnmark\@empty
    \global\let\@corref\@empty  
    \global\let\sep\@empty}%
    \@eadauthor={#1}
}
\makeatother
\date{}
\begin{document}

\begin{frontmatter}



\title{On the ability of phase field fatigue to simultaneously predict S-N and Paris law behaviour, and the short-to-long crack transition regime}


\author{Alireza Golahmar\fnref{DTU,VF}}

\author{Christian F. Niordson\fnref{DTU}}

\author{Emilio Mart\'{\i}nez-Pa\~neda\corref{cor1}\fnref{OXFORD}}
\ead{emilio.martinez-paneda@eng.ox.ac.uk}

\address[DTU]{Department of Mechanical Engineering, Technical University of Denmark, DK-2800 Kgs. Lyngby, Denmark}

\address[VF]{Vattenfall Offshore Wind, Copenhagen, Denmark}

\address[OXFORD]{Department of Engineering Science, University of Oxford, Oxford OX1 3PJ, UK}

\cortext[cor1]{Corresponding author.}

\begin{abstract}
Numerous fatigue models have been presented in recent years that can qualitatively capture S-N curve and Paris law behaviour. Some have been formulated to quantitatively predict one of these two limiting regimes, but not both. Here, we \textcolor{black}{show that a phase field fatigue model with a power-law damage accumulation law, calibrated from S-N data alone, can capture} both fatigue crack initiation and growth under arbitrary loading scenarios and specimen geometries. The model establishes a direct link between S-N curve data and fatigue crack growth rates, enabling either to be predicted from the other, as demonstrated against experiments in PMMA. We further provide an independent \textcolor{black}{analytical derivation indicating} that S–N and Paris law behaviour are quantitatively linked in \textcolor{black}{brittle} solids undergoing fatigue damage, consistent with the predictions of the phase field model. Importantly, the model also naturally captures the intermediate short-to-long crack regime, enabling fatigue life prediction for arbitrary crack lengths. This effectively generalises, \textcolor{black}{within a phase field framework,} the Kitagawa-Takahashi diagram from infinite fatigue life to any choice of number of cycles (finite life). The ability to predict fatigue crack growth under mixed-mode conditions is also assessed, showing an excellent agreement with experimental crack paths. Taken together, these results demonstrate a unified predictive framework spanning crack initiation, short-crack growth, and long-crack propagation, in which the characteristic fatigue regimes and their transitions emerge naturally without independent prescription or calibration. \\

\end{abstract}


\end{frontmatter}

\section{Introduction} 
\label{Sec:Intro}

\begin{figure}[hbt!]
    \centering
    \includegraphics[width=1\textwidth]{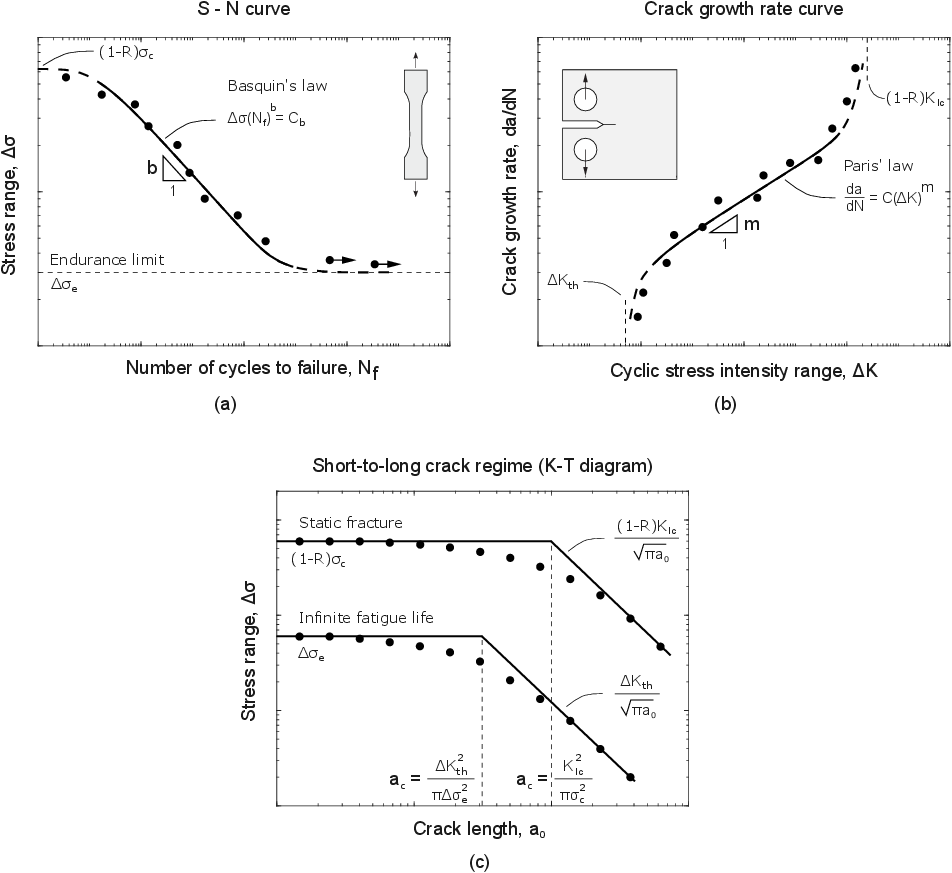}
    \caption{(a) S-N or Wöhler curve with Basquin's law. (b) Crack growth rate curve with Paris' law. (c) Short to long crack regime, typically characterised through the Kitagawa-Takahashi diagram.}
    \label{fig:intro}
\end{figure}

Material fracture caused by cyclic loading (fatigue) is widely considered as the primary cause for failure in engineering components \citep{Suresh1998}. Fatigue can be broadly divided into two stages: crack nucleation and subsequent crack growth. The nucleation stage is dominated by the microstructure of the material and small-scale slip localisation mechanisms \citep{stinville2022origins}. This `crack incubation' stage accounts for most of the fatigue life of macroscopically defect-free components and, therefore, it is typically quantified through uniaxial tests on smooth samples subjected to different load ranges (stress $\Delta\sigma$ or strain $\Delta\varepsilon$). The resulting stress- or strain-range versus number of cycles to failure ($N_f$) is known as S-N curves or Wöhler curves \citep{Wohler1870}. As shown in Fig. \ref{fig:intro}a, the S-N curve is typically fitted using Basquin’s law (or Coffin-Manson's law, in the low-cycle regime), which is given as: $\Delta\sigma (N_f)^b = C_b$, where $b$ and $C_b$ are fitting parameters. On the other hand, the fatigue behaviour of cracked components is characterised by fatigue crack growth experiments, whereby the fatigue crack growth rate $\text{d}a/\text{d}N$ is measured as a function of the cyclic stress intensity factor range $\Delta K$. As illustrated in Fig. \ref{fig:intro}b, the majority of the fatigue crack growth rate data can be fitted with an equation of the type: $\text{d}a/\text{d}N=C \left( \Delta K \right)^m$, known as Paris law \citep{Paris1963}, where $C$ and $m$ are fitting constants. These two regimes have been traditionally assessed independently, and mostly through empirical laws, which dominate engineering practice. However, the development of damage mechanics modelling techniques provides an opportunity to bring mechanistic background into well-established empirical fatigue laws and link these two regimes of behaviour. There is also significant interest in predicting material behaviour in between these two limiting scenarios, in the so-called short-to-long crack regime. To this end, engineers often make use of the so-called Kitagawa-Takahashi diagram, illustrated in Fig. \ref{fig:intro}c, which links the crack length to the failure stress. While it is possible to theoretically estimate Kitagawa-Takahashi curves for the cases of static fracture and infinite fatigue life, the ability to predict crack-size dependent failure conditions for an arbitrary finite number of cycles remains an elusive goal. \\

A wide range of damage models have been presented to describe fatigue behaviour at the continuum scale \citep{bhattacharya1998continuum,roe2003irreversible,oller2005continuum}. These go beyond fatigue engineering rules, enabling the consideration of multi-axial and non-proportional loading conditions, as well as non-conventional loading histories (e.g., overloads, variable amplitude and mean stress effects, \textit{etc.}). Recent years have seen the development of phase field fatigue models \citep{Carrara2020,Khalil2022,castillon2025phase}, which provide a promising avenue to deliver predictions across fatigue regimes of behaviour due to their intrinsic link to fracture mechanics theory \citep{bourdin2000numerical}. While different approaches have been followed in the development of phase field fatigue formulations (see, e.g., \citealp{Lo2019,seiler2020efficient,hasan2021phase,lucarini2023fft,li2023review,sarem2025micromechanics}), most models introduce a fatigue history variable and an associated degradation function that evolve with the (cyclic) loading history and degrade the material toughness $G_c$ \citep{Carrara2020,ulloa2021phase,ge2024combining,waseem2024phase} - a natural extension to phase field fracture formulations \citep{alessi2023endowing,saha2024griffith}. Phase field fatigue models have attracted significant attention and have been applied to a number of materials and applications, including hydrogen-embrittled metals \citep{Golahmar2022,cui2024computational}, Li-Ion battery degradation \citep{ai2022coupled,noii2024fatigue}, shape memory alloys \citep{Simoes2021,simoes2022modelling}, piezoelectric components \citep{tan2022phase}, cementitious materials \citep{baktheer2024phase,dong2024framework}, magnetostrictive alloys \citep{sun2024micromagnetic}, additively manufactured solids \citep{tang2025macroscopically}, and fibre-reinforced composites \citep{li2024phase}. Also, significant efforts have been allocated to accelerating the computation times of phase field fatigue models \citep{jaccon2023adaptive,Kristensen2023,heinzmann2024adaptive}, which typically retain the ability to deliver predictions for arbitrary loading histories at the cost of conducting computationally expensive cycle-by-cycle calculations. From a mechanistic perspective, the most appealing aspect of phase field fatigue schemes is their ability to capture typical fatigue regimes of behaviour as a natural output of the model (i.e., without fitting), based on fracture and fatigue properties \citep{jukic2023calibration}. As such, phase field fatigue models have been presented that can predict the Paris law regime \citep{Carrara2020}, while other phase field fatigue formulations have focused on predicting S-N curve behaviour \citep{Golahmar2023}. Importantly, these two main fatigue regimes have only been \emph{independently} captured; there is a need to develop a phase field fatigue formulation capable of quantitatively predicting both the nucleation and long crack growth regimes, as well as the transition between the two (the so-called \emph{short-to-long crack} regime).\\

\textcolor{black}{In this work, we show that a phase field fatigue formulation endowed with a power-law damage accumulation law \citep{Golahmar2023} can quantitatively capture both S-N curve and fatigue crack growth rate behaviour. An independent analytical} treatment (see \ref{Sec:appendixA} for details) reveals that the two limiting regimes of fatigue behaviour are intrinsically and quantitatively linked for the case of \textcolor{black}{ideally} brittle materials. Model predictions reveal its ability to quantitatively predict fatigue crack growth rates from S-N curve data (and \textit{vice versa}), as confirmed by benchmarking against experiments conducted on PMMA. Moreover, the model is shown to be able to capture the intermediate short-to-long crack regime, demonstrating the ability to generalise the Kitagawa–Takahashi diagram \citep{kitagawa1976applicability} to finite life, and therefore predict fatigue failures for any choice of crack size. Mixed-mode conditions are also explored to assess the ability of the model to predict fatigue crack growth along complex trajectories; again, an excellent agreement with experiments is attained. The remainder of this manuscript is structured as follows. The theoretical aspects of the phase field fatigue model presented are discussed in Section \ref{Sec:Theory}, with details of the numerical implementation given in \ref{Sec:Numerical}. The results obtained, spanning boundary layer, compact tension (CT) and notched plate boundary value problems are presented in Section \ref{Sec:Results}. Finally, concluding remarks are given in Section \ref{Sec:Conclusions}.

\section{A phase field model for fatigue damage} 
\label{Sec:Theory}

This section introduces a theoretical framework that describes the behaviour of a solid occupying any given volume $\Omega \subset \mathbb{R}^{\delta} \; (\delta \in [1,2,3])$, with an external boundary $\partial \Omega \subset \mathbb{R}^{\delta -1}$ with outward normal vector $\mathbf{n}$. The framework is constructed by applying the fundamental concepts of rate-independent systems, which are expressed through an equilibrium of energy and a dissipation inequality. Additionally, the framework incorporates specific assumptions, including small deformations, negligible impact of inertia, and isothermal conditions.
\subsection{Field variables and kinematics} 
\label{sec:kinematics}

The displacement $\textbf{u}$ and the phase field $\phi$ are the primary field variables of the problem. From the former, a strain $\bm{\varepsilon}$ can be obtained as,
\begin{equation}
    \bm{\varepsilon}=\dfrac{1}{2}\left(\nabla^{\mathsf{T}}\mathbf{u}+\nabla\mathbf{u}\right)
\end{equation}

The phase field variable, denoted as $\phi \in [0; 1]$, can be interpreted as a measure of damage. It exhibits a monotonic increase ($\dot{\phi}\geqslant0$), with a value of $\phi=0$ representing an undamaged material point and $\phi=1$ indicating the presence of a crack. The phase field variable $\phi$ is smooth and continuous, enabling discrete cracks to be represented in a smeared manner. The extent of this smearing is controlled by a length scale parameter $\ell$. This implicit, diffuse representation of cracks enables approximating the fracture energy across a discontinuous surface. It also enables expressing, in a numerically-amenable variational form, the energy balance underpinning the thermodynamics of fracture \citep{bourdin2000numerical}; cracking is predicted to take place when the energy stored in the material is equal to or larger than the energy required to grow a crack, as characterised by the material toughness $G_c$ \citep{Tanne2018,Kristensen2021}. To incorporate time and history-dependent phenomena into the rate-independent fracture description, a cumulative history variable $\bar{\alpha}$ is introduced, satisfying $\dot{\bar{\alpha}}\geqslant0$ at the current time $\tau$. Furthermore, a fatigue degradation function $f(\bar{\alpha})$ is incorporated to capture the degradation in fracture resistance with cyclic loading. Accordingly, the fracture energy is formulated as follows,
\begin{equation}
    \Psi^{s}=\int_{0}^{t}\int_{\Omega} f(\bar{\alpha}(\tau)) \, G_{c} \, \dot{\gamma}_{\ell}(\phi,\nabla\phi)\, \mathrm{d}V \mathrm{d}\tau
    \label{eq:Pis^s_fatigue}
\end{equation}
where $\gamma_{\ell}$ is the crack density function.

\subsection{Principle of virtual power. Balance of forces} 
\label{Sec:VWP}

To derive the equilibrium equations of the problem, the principle of virtual power is employed. For the displacement $\textbf{u}$, the external boundary is divided into two distinct parts: $\partial \Omega_u$ and $\partial \Omega_h$, where the displacement and traction $\mathbf{h}$ can be prescribed, respectively. A body force field per unit volume $\mathbf{b}$ can also be specified. For the phase field variable $\phi$, a microtraction $\mathfrak{f}$ can be prescribed on $\partial\Omega_{\mathfrak{f}}$. Consequently, the external and internal virtual powers can be given as:
\begin{equation}
\label{eq:VWP}
\begin{split}
    \dot{\mathcal{W}}_{\text{ext}} &=\int_{\partial \Omega}\Big\{\mathbf{h} \cdot \dot{\mathbf{u}}+\mathfrak{f} \dot{\phi}\Big\} \,\mathrm{d}S + \int_{\Omega} \mathbf{b} \cdot \dot{\mathbf{u}}\, \mathrm{d}V\\[3mm]
    \dot{\mathcal{W}}_{\text{int}} &= \int_{\Omega}\left\{\bm{\sigma}: \nabla \dot{\mathbf{u}}+\omega \dot{\phi}+\bm{\xi} \cdot \nabla \dot{\phi}\right\} \, \mathrm{d}V
\end{split}
\end{equation}
where $\bm{\sigma}$ denotes the stress tensor, and $\omega$ and $\bm{\xi}$ the phase field micro-stress variables. By applying the fundamental lemma of calculus of variations and Gauss' divergence theorem to the principle of virtual power ($\dot{\mathcal{W}}_{\text{int}}-\dot{\mathcal{W}}_{\text{ext}}=0$), we obtain a set of local force balances (in $\Omega$)
\begin{equation} \label{eq:SF2}
\begin{aligned}
\nabla \cdot \bm{\sigma}+\mathbf{b}=\mathbf{0} & \\[3mm]
\nabla \cdot \bm{\xi}-\omega=0 & 
\end{aligned}
\end{equation}
and a set of boundary conditions (on $\partial\Omega$)
\begin{equation} \label{eq:NTBC3}
\begin{aligned}
\mathbf{h}=\bm{\sigma} \cdot \mathbf{n} \\[3mm]
\mathfrak{f} =\bm{\xi} \cdot \mathbf{n} & 
\end{aligned}
\end{equation}
\subsection{Free-energy imbalance} 
\label{sec:EnergyImbalance}

Considering the Helmholtz free energy per unit volume $\psi\left(\bm{\varepsilon},\phi,\nabla \phi \right)$ and the external work $\mathcal{W}_{\text{ext}}$, we formulate the Clausius–Duhem inequality (or principle of dissipation) to ensure that the first two laws of thermodynamics are fulfilled,
\begin{equation} \label{eq:CDI3}
    \int_{\Omega} \dot{\psi} \,\mathrm{d} V-\int_{\partial \Omega} \dot{\mathcal{W}}_{\text{ext}} \, \mathrm{d} S \leqslant 0\,,
\end{equation}
Then, inserting Eqs. (\ref{eq:VWP}) and (\ref{eq:NTBC3}) and utilising the divergence theorem, the local free-energy inequality can be obtained
\begin{equation}
    \left(\bm{\sigma}-\frac{\partial \psi}{\partial \bm{\varepsilon}}\right): \dot{\bm{\varepsilon}}+
    \left(\omega-\frac{\partial \psi}{\partial \phi}\right) \dot{\phi}+
    \left(\xi-\frac{\partial \psi}{\partial \nabla \phi}\right) \cdot \nabla \dot{\phi} \geqslant 0
    \label{eq:DC3}
\end{equation}
The free energy density $\psi$ is defined in terms of the elastic strain energy density $\psi^e$ and the regularised fracture surface energy density $\psi^s$ as
\begin{equation}
    \psi(\bm{\varepsilon}, \phi, \nabla \phi \,|\: \bar{\alpha})= \psi^e(\bm{\varepsilon},\phi) + \psi^s( \phi, \nabla \phi \,|\: \bar{\alpha})
    \label{eq:FreeEnergyDensity}
\end{equation}

\subsection{Constitutive theory} 
\label{sec:ConstitutiveTheory}

Expanding upon the given definition of the free energy (\ref{eq:FreeEnergyDensity}), we will now formulate a constitutive theory that resolves the interplay between deformation, fracture, and fatigue.

\subsubsection{Elasticity} 
\label{sec:Elasticity}

The strain energy density $\psi^{e}$ is defined as a function of the strains $\bm{\varepsilon}$, the isotropic linear elastic stiffness tensor $\bm{\mathcal{L}}_{0}$, and a degradation function $g(\phi)$ associated with the phase field. The expression for $\psi^{e}$ can be given as follows:
\begin{equation}
    \psi^e(\bm{\varepsilon},\phi)=g(\phi)\psi^{e}_{0}(\bm{\varepsilon})\hspace{5mm}\text{with}\hspace{5mm}\psi^{e}_{0}(\bm{\varepsilon})=\dfrac{1}{2}\bm{\varepsilon}^{\mathsf{T}} : \bm{\mathcal{L}}_{0} : \bm{\varepsilon}
    \label{eq:ElasticEnergyDensity}
\end{equation}
where $\psi^{e}_{0}$ corresponds to the strain energy density of an undamaged isotropic solid. Accordingly, the stress tensor $\bm{\sigma}$ can be determined as,
\begin{equation}
    \bm{\sigma}=\frac{\partial \psi}{\partial \bm{\varepsilon}}=g(\phi) \bm{\mathcal{L}}_{0}: \bm{\varepsilon}
    \label{eq:CauchyStress}
\end{equation}
\subsubsection{Fracture surface energy} \label{sec:FractureSurfaceEnergy}
Next, we will establish the definition of the fracture surface energy density $\psi^s$ based on Eq. (\ref{eq:Pis^s_fatigue}). This energy density is determined by the phase field $\phi$, its gradient $\nabla \phi$, and a fatigue degradation function $f(\bar{\alpha})$, which will be discussed in detail later. The expression for $\psi^s$ can be written as follows:
\begin{equation}
    \psi^s( \phi, \nabla \phi \,|\: \bar{\alpha})= f(\bar{\alpha}) \, G_{c} \, {\gamma}_{\ell}(\phi,\nabla\phi)
    \label{eq:FractureEnergyDensity}
\end{equation}
where the crack surface density functional $\gamma_\ell$ is here specified as:
\begin{equation}
    \gamma_{\ell}(\phi,\nabla\phi)=\frac{1}{4 c_{w}}\left(\frac{w(\phi)}{\ell}+\ell|\nabla \phi|^{2}\right) \hspace{5mm}\text{with}\hspace{5mm}  c_{w}=\int_{0}^{1} \sqrt{w(\zeta)}\, \mathrm{d} \zeta
\end{equation}
\noindent Here, $w(\phi)$ denotes the geometric crack function, which will be subsequently defined, and $c_w$ is a scaling factor.
\subsubsection{Strain energy decomposition} 
\label{sec:StrainEnergyDecomposition}

To prevent cracking under compression, the strain energy density can be separated into two components: active ($\psi^{+}$, associated with tension) and inactive ($\psi^{-}$, related to compression)
\begin{equation}
\psi^{e}\left(\bm{\varepsilon},\phi\right)=g(\phi)\,\psi^{+}_{0}(\bm{\varepsilon})+\psi^{-}_{0}(\bm{\varepsilon})
    \label{eq:Decomposition}
\end{equation}
with only the active part being considered to drive the evolution of the phase field. Various decomposition splits have been suggested in the literature \citep{Amor2009,Miehe2010a}. Here, the so-called \emph{no-tension} split by Freddi and Royer-Carfagni \citep{Freddi2010} is adopted, as it has been shown to be rigorous for the treatment of phase field fatigue \citep{Golahmar2023,Kristensen2023}. The no-tension split is defined as,
\begin{equation}
    \psi_{0}^{\pm}(\bm{\varepsilon})=\frac{1}{2}\lambda\operatorname{tr}^2(\bm{\varepsilon}_\pm)+\mu \operatorname{tr}\left(\bm{\varepsilon}_{\pm}^{2}\right) \hspace{5mm}\text{with}\hspace{5mm}  \bm{\varepsilon}_{\pm}=\text{sym}_{\pm}(\bm{\varepsilon})
    \label{eq:decFreddi}
\end{equation}
where \textcolor{black}{$\text{sym}_{\pm}(\bm{\varepsilon})$ denotes the decomposition of the strain tensor into a positive semi-definite part, associated with crack opening, and the remainder, which carries only compressive stresses.} In Eq. (\ref{eq:decFreddi}), $\lambda$ and $\mu$ are the Lamé parameters. The reader is referred to Refs. \citep{Lo2019,Kristensen2023} for details regarding its 3D implementation. \\

The consideration of Eq. (\ref{eq:Decomposition}) in the balance of linear momentum brings computationally-undesired non-linearities. To prevent this, the so-called \emph{hybrid} scheme by \citet{Ambati2015a} is adopted, whereby the strain energy split is only considered for the phase field balance equation. \textcolor{black}{Consequently, under plane stress conditions, $\sigma_{33}=0$ holds exactly, and the out-of-plane strain entering Eq.~(\ref{eq:decFreddi}) follows directly from the elastic plane stress condition, $\varepsilon_{33} = -\nu(\varepsilon_{11}+\varepsilon_{22})/(1-\nu)$, without requiring a nested solution.}

\subsubsection{Irreversibility condition}

Damage is, generally, an irreversible process, and as such the phase field evolution behaviour must adhere to the $\dot{\phi}\geqslant0$ condition. To this end, following the work by \citet{Miehe2010b}, we introduce a history variable field $\mathcal{H}$, which drives the evolution of the phase field and is defined, at a time $t$, as
\begin{equation}
    \mathcal{H}=\max _{\tau \in[0, t]} \psi_{0}^+(\bm{\varepsilon}(x, \tau))\,,
    \label{eq:H}
\end{equation}
Accordingly, this enforces the Karush-Kuhn-Tucker (KKT) conditions for both loading and unloading scenarios:
\begin{equation}
    \psi_{0}^+ - \mathcal{H} \leqslant 0 \,\text{,} \hspace{10mm} \dot{\mathcal{H}} \geqslant 0 \,\text{,} \hspace{10mm} \dot{\mathcal{H}}(\psi_{0}^+-\mathcal{H})=0
    \centering
\end{equation}

\subsubsection{Phase field micro-force variables} \label{sec:PhaseFieldMicro-forceVariables}

To derive the phase field micro-stress variables $\omega$ and $\bm{\xi}$, let us first consider the constitutive definitions given in Eqs. (\ref{eq:ElasticEnergyDensity}), (\ref{eq:FractureEnergyDensity}), and (\ref{eq:H}). Thus, the free energy density can be formulated as,
\begin{equation}
    \psi(\bm{\varepsilon}, \phi, \nabla \phi \,|\: \bar{\alpha})= g(\phi)\mathcal{H} + f(\bar{\alpha})\frac{G_{c}}{4 c_{w}}\left(\frac{w(\phi)}{\ell}+\ell|\nabla \phi|^{2}\right)
\end{equation}
\noindent and the micro-stress phase field variables read
\begin{equation}
    \omega=\frac{\partial \psi}{\partial \phi}=g^{\prime}(\phi)\mathcal{H}+f(\bar{\alpha}) \frac{G_c}{4 c_{w} \ell} w^{\prime}(\phi) \,\,\,\,\,\,\,\,\,\,\,\,\,\,
    \bm{\xi}=\frac{\partial \psi}{\partial \nabla \phi}=f(\bar{\alpha})\frac{G_c\ell}{2 c_{w}}  \nabla \phi
\end{equation}

By integrating these constitutive relations into the phase field balance equation (\ref{eq:SF2}b), the following strong form equation for the evolution of phase field damage under cyclic loading is obtained;
\begin{equation}
    \frac{G_{c} f(\bar{\alpha})}{2 c_{w}}\left(\frac{w^{\prime}(\phi)}{2 \ell}-\ell \nabla^{2} \phi\right)-\frac{G_{c} \ell}{2 c_{w}} \nabla \phi \nabla f(\bar{\alpha})+g'(\phi)\mathcal{H}=0
    \label{eq:StrongFormPhi}
\end{equation}
\subsubsection{Degradation and dissipation functions} \label{sec:Deg_Dissip_Funcs}

Let us first define the phase field degradation function $g(\phi)$, which modulates the loss of stiffness with evolving damage and must satisfy the following conditions:
\begin{equation}
    g(0)=1, \hspace{10mm} g(1)=0, \hspace{10mm} g'(\phi)\leqslant0 \hspace{10mm}\text{for}\hspace{4mm} 0\leqslant \phi \leqslant 1
\end{equation}
with the first two conditions acting as boundaries for the intact and fully fractured states, while the last condition ensures the convergence of $\partial \psi/\partial \phi$ to a final value upon reaching a fully fractured state. These conditions are here fulfilled by using a quadratic degradation function:
\begin{equation}
    g(\phi)=(1-\phi)^2
    \label{eq:gphi}
\end{equation}

We shall then define a damage dissipation function $w(\phi)$, which controls the energy dissipation arising from cracking and must satisfy the following:
\begin{equation}
    w(0)=0, \hspace{10mm} w(1)=1, \hspace{10mm} w^{\prime}(\phi) \geqslant0 \hspace{10mm}\text{for}\hspace{4mm} 0 \leqslant \phi \leqslant 1
\end{equation}

Here, $w(\phi)$ is defined following the so-called \texttt{AT1} phase field model \citep{Pham2011}, resulting in $w(\phi) = \phi$ and $c_w = 2/3$. This entails the assumption of a linear elastic stress-strain response prior to the onset of damage. From a numerical implementation perspective, this requires establishing a fracture driving force threshold, denoted as $\mathcal{H}_\mathrm{min}$, enriching the definition of the history field, Eq. (\ref{eq:H}), such that 
\begin{equation}
    \mathcal{H}=\max \left\{\max _{\tau \in[0, t]} \psi_{0}^+(\bm{\varepsilon}(\mathbf{x}, \tau)),\: \mathcal{H}_\mathrm{min}\right\} \hspace{5mm}\text{with}\hspace{5mm} \mathcal{H}_\mathrm{min}=\frac{3G_c f(\bar{\alpha})}{16\ell}
    \label{eq:H_AT1}
\end{equation}

The above-described choices of degradation and dissipation functions enable providing a specific definition of the material strength $\sigma_c$, as a function of Young's modulus $E$, the material toughness $G_c$, and the phase field length scale $\ell$. For the homogeneous case and the \texttt{AT1} model 
\begin{equation}
\sigma_{c}=\sqrt{\dfrac{3 E G_{c}}{8\ell}}
    \label{eq:sigmac}
\end{equation}

\noindent with the associated critical strain being  $\varepsilon_{c}=\sqrt{3G_c/ (8 \ell E)}$. The ability of phase field models to encompass the definition of a material strength enables predicting crack nucleation and capturing both strength and toughness-dominated failures \citep{Tanne2018,Kristensen2021}. As shown below, this feature is fundamental to capturing the crack size effect in fatigue. 
\subsubsection{Fatigue damage} \label{Sec:FatigueDamage}

Several ingredients characterise the present phase field fatigue formulation. First, a driving force for fatigue damage must be defined, denoted $\alpha$. To this end, we follow the work by \citet{Carrara2020} and retain consistency with the energetic description of crack growth underpinning phase field fracture models; i.e., the fatigue history variable corresponds to the active part of the strain energy density:
\begin{equation}
    \alpha=g(\phi)\psi^{+}_{0}(\bm{\varepsilon})
    \label{eq:alph}
\end{equation}

Second, a fatigue degradation function $f(\bar{\alpha})$ must be defined, which is driven by the cumulation of the fatigue history variable ($\alpha$) and degrades the material toughness as a function of the cyclic loading history, following the concept first presented by \citet{Alessi2018b}. In this work, the fatigue degradation function proposed by \citet{Seles2021} is considered:
\begin{equation}
f(\bar{\alpha})={\left(1-\dfrac{\bar{\alpha}}{\bar{\alpha}+\bar{\alpha}_{0}}\right)^{2}} \hspace{7mm}\text{for}\hspace{2mm} \bar{\alpha} \in \left[0,\,+\infty\right[
\label{eq:Fdegs}
\end{equation}
\noindent where $\bar{\alpha}_{0}$ is a material fatigue parameter controlling the intercept of the S–N curve and estimated directly from experimental S–N data, (see Section~\ref{Sec:Calibration} for details).\\

Finally, it remains to define the cumulated history variable $\bar{\alpha}$ as a function of the fatigue history variable $\alpha$. This is a critical step in the development of phase field fatigue theories as an appropriate definition $\bar{\alpha}$ can bring additional mechanistic modelling capabilities and significantly accelerate calculations \citep{Golahmar2023,Kristensen2023}. To this end, \textcolor{black}{following \citet{Carrara2020}, $\bar{\alpha}$ and} its evolution within the time discretisation can be defined as, 
\begin{equation}
    \textcolor{black}{\bar{\alpha}(\mathbf{x},t) = \int_{0}^{t} \dot{\bar{\alpha}} \, \mathrm{d}\tau, \hspace{10mm}} \bar{\alpha}_{t+\Delta t} = \bar{\alpha}_{t} + \int_{t}^{{t+\Delta t}} \dot{\bar{\alpha}} \, \mathrm{d}\tau \textcolor{black}{\,\approx\,} \bar{\alpha}_{t} + \textcolor{black}{\Delta N} \Delta \bar{\alpha}
    \label{eq:alphB}
\end{equation}
which enables the integration of multiple load cycles \textcolor{black}{$\Delta N>1$} within a single increment. \textcolor{black}{Here, the pseudo-time $t$ is measured in load cycles, such that the accumulation rate is given by the fatigue damage accumulated per cycle, i.e., $\dot{\bar{\alpha}} = \Delta\bar{\alpha}$, with $\Delta\bar{\alpha}$ defined in Eq.~(\ref{eq:dalphB_3}) and evaluated implicitly at $t+\Delta t$ within the monolithic solution scheme (\ref{Sec:Numerical}), and $\Delta N = \Delta t$ ($\Delta N = 1$ for $\Delta t < 1$).} Following \citet{Golahmar2023}, for constant-amplitude loading, internal increments within a cycle can be replaced by a constant (representative) load—typically the peak amplitude—in what is known as the Constant Load Accumulation (CLA) approach. For high-cycle fatigue, \citet{Kristensen2023} extended this method by integrating multiple load cycles within a single increment, yielding significant computational savings with minimal loss of accuracy. These assumptions are suited to high-cycle fatigue conditions, where the material response remains largely linear and phenomena such as compressive plasticity or unstable crack growth are negligible. However, in more complex loading scenarios, multiple points within a load cycle may be relevant and must be taken into account. The dimensionless quantity $\Delta \bar{\alpha}$ represents the method used to account for fatigue damage accumulation. In our previous study \citep{Golahmar2023}, we proposed a comprehensive formula for fatigue damage accumulation during a single reversal per cycle, taking into account three factors: (i) the slope of the S-N curve, (ii) the material's endurance limit, and (iii) the impact of the stress ratio. The formula can be expressed as follows:
\begin{equation}
    \Delta \bar{\alpha}=\left(\frac{\alpha_{\text{max}}}{\textcolor{black}{\alpha_c}}\right)^n \left(\frac{1-R}{2}\right)^{2\kappa n} H\left(\max _{\tau \in[0, t]} \alpha_{\mathrm{max}} \left(\frac{1-R}{2}\right)^{2\kappa}-\alpha_e\right)
    \label{eq:dalphB_3}
\end{equation}
\noindent where $H(\cdot)$ denotes the Heaviside step function and $n$ is a material fatigue parameter linked to the slope of the S-N curve and can be calibrated from experimental S–N data (see Section~\ref{Sec:Calibration} for details). \textcolor{black}{The definition of a power-law term is a key element of the model, enabling the predictive capabilities demonstrated below}. The maximum value of the fatigue history variable is denoted as $\alpha_\mathrm{max}$ and can be estimated at the cycle peak during one reversal. To maintain dimensional coherence, a normalization parameter \textcolor{black}{$\alpha_c$} $= \sigma_c\varepsilon_c/2$ is defined. The fatigue threshold variable (or endurance coefficient) $\alpha_e = \sigma_e^2/(2E)$ represents the point below which cyclic damage does not occur, with $\sigma_e$ denoting the material's endurance stress limit. The stress ratio $R$ is defined by means of the maximum principal stress $\sigma_1$, as the ratio between its lowest value to its highest value within a cycle: $R=\sigma_{1,\mathrm{min}}/\sigma_{1,\mathrm{max}}$. The inclusion of $R$ is inspired by the Walker mean stress relationship \citep{Walker1970}, widely used to improve Basquin-type laws to accommodate non-zero mean stresses. To characterise the material's susceptibility to mean stress, a material constant $\kappa$ is introduced, which ranges from 0 to 1. Throughout this paper, unless otherwise stated, we utilise $\kappa=0.5$, where the Walker equation simplifies to the well-known Smith-Watson-Topper (SWT) relationship \citep{Smith1970}.
\subsection{Estimation of fatigue parameters \texorpdfstring{$n$}{n} and \texorpdfstring{$\bar{\alpha}_0$}{alpha0} from experimental S-N data}
\label{Sec:Calibration}

The fatigue parameters $n$ and $\bar{\alpha}_0$ can be linked directly to the slope and intercept of Basquin's law, enabling their calibration from experimental S-N data. \textcolor{black}{Basquin's law is only used for this calibration, under homogeneous uniaxial conditions. Locally, fatigue damage is driven by the scalar energy quantity $\alpha$, Eq.~(\ref{eq:alph}), which is defined for any multiaxial stress state, so no equivalent stress needs to be prescribed.} Consider constant-amplitude cyclic loading with load ratio $R=\sigma_{\min}/\sigma_{\max}<1$, so that the stress amplitude is $\sigma_a=r\,\sigma_{\max}$ with $r=(1-R)/2$, and let $\alpha_e=0$ and $\kappa=0.5$. For the \texttt{AT1} model, the homogeneous response remains linear elastic ($\phi=0$) until failure, so that the fatigue history variable equals the \emph{undamaged} strain energy density, $\alpha=\psi_0^{+}(\bm{\varepsilon})$, with $\alpha_{\max}=\sigma_{\max}^2/(2E)$ and $\alpha_c=\sigma_c^2/(2E)$. The accumulated fatigue history at failure then follows from Eqs.~(\ref{eq:alphB}) and (\ref{eq:dalphB_3}) as
\begin{equation}
    \bar{\alpha}
    = N_f\left(\frac{\alpha_{\max}}{\alpha_c}\right)^{n} r^{\,n}
    = N_f\left(\frac{\sigma_{\max}}{\sigma_c}\right)^{2n} r^{\,n}
    \label{eq:Calibration_1}
\end{equation}

Considering the homogeneous solution to Eq.~(\ref{eq:StrongFormPhi}) and the fatigue degradation function in Eq.~(\ref{eq:Fdegs}), failure occurs when the degraded strength reduces to the peak applied stress:
\begin{equation}
    \left(\frac{\sigma_{\max}}{\sigma_c}\right)^2
    = f(\bar{\alpha})
    = \left(\frac{\bar{\alpha}_0}{\bar{\alpha}+\bar{\alpha}_0}\right)^2
    \label{eq:Calibration_2}
\end{equation}
which, after substitution of Eq.~(\ref{eq:Calibration_1}), yields
\begin{equation}
    \bar{\alpha}_0
    = \frac{N_f\left(\dfrac{\sigma_{\max}}{\sigma_c}\right)^{2n+1} r^{\,n}}
    {1-\dfrac{\sigma_{\max}}{\sigma_c}}
    \label{eq:Calibration_3}
\end{equation}

To relate the fatigue exponent $n$ to experimental S-N data, the high-cycle fatigue regime is considered, where $\sigma_{\max}/\sigma_c\ll1$ and the S-N curve at a given $R$ follows Basquin's law. As S-N data are commonly reported in terms of the stress amplitude, the relation is written here as $\sigma_a N_f^{\,b}=C_b(R)$, with $b>0$ (note that $C_b$ differs by a factor of two from its definition in terms of $\Delta\sigma=2\sigma_a$ in Fig.~\ref{fig:intro}a, while $b$ is unaffected). Using $\sigma_{\max}=\sigma_a/r$, Eq.~(\ref{eq:Calibration_3}) reduces to
\begin{equation}
    \bar{\alpha}_0
    \simeq N_f\left(\frac{\sigma_{\max}}{\sigma_c}\right)^{2n+1} r^{\,n}
    = N_f\, r^{-(n+1)}\left(\frac{\sigma_a}{\sigma_c}\right)^{2n+1}
    = r^{-(n+1)}\left(\frac{C_b}{\sigma_c}\right)^{2n+1}
    N_f^{\,1-b(2n+1)}
    \label{eq:Calibration_4}
\end{equation}

Since $\bar{\alpha}_0$ is a material parameter and should be independent of the particular fatigue life $N_f$, the exponent of $N_f$ in Eq.~(\ref{eq:Calibration_4}) must vanish, yielding
\begin{equation}
    n=\frac{1/b-1}{2}
    \label{eq:Calibration_5}
\end{equation}
Hence the model predicts S-N curves of equal slope for all $R$. Requiring $\bar{\alpha}_0$ to be independent of $R$ as well gives the mean-stress dependence of the Basquin coefficient,
\begin{equation}
    C_b(R)=C_b(-1)\left(\frac{1-R}{2}\right)^{(1+b)/2}
    \label{eq:Calibration_6}
\end{equation}

Accordingly, the fatigue exponent $n$ is determined from the slope of the Basquin S-N curve, while $\bar{\alpha}_0$ is subsequently estimated from Eq.~(\ref{eq:Calibration_3}) using a representative stress amplitude--life pair $(\sigma_a,N_f)$ from the linear high-cycle portion of the fitted S-N curve, with $\sigma_{\max}=\sigma_a/r$. Stress levels sufficiently below $\sigma_c$ are preferred so that the selected data set lies within the Basquin regime. For experimental S-N data without a distinct endurance limit and with stresses well below $\sigma_c$, Eq.~(\ref{eq:Calibration_3}) admits the approximation $\bar{\alpha}_0\simeq r^{-(n+1)}\left(C_b/\sigma_c\right)^{1/b}$, which recovers $\bar{\alpha}_0\simeq\left(C_b/\sigma_c\right)^{1/b}$ for $R=-1$.

\section{Results}
\label{Sec:Results}

We proceed to assess the capabilities of our phase field fatigue model through selected numerical experiments. First, in Section \ref{sec:BoundaryLayer_inert}, a boundary layer model is used to predict fatigue crack growth behaviour, gain insight into the model inputs and outputs through a parametric study, and demonstrate the ability of the model to predict fatigue crack growth behaviour from S-N curves (and vice versa). This last important point is also demonstrated analytically, providing a link between S-N curves and Paris law behaviour. A quantitative link is found, and this is subsequently demonstrated in Section \ref{sec:CT_test}, where numerical experiments on compact tension PMMA samples are shown to accurately predict fatigue crack growth rates from their S-N curve. Once shown that the model can quantitatively capture the two limiting cases (long crack and defect-free samples) with a single set of parameters, its ability to predict the transition between the two is explored in Section \ref{sec:Size_effect}. The results show that the model can generalise the Kitagawa-Takahashi diagram to finite life, \textcolor{black}{which, to the authors' knowledge, has not previously been achieved within a phase field framework}. Finally, we assess the model's ability to predict mixed-mode curvilinear crack path trajectories by conducting numerical experiments on single-edge notched samples containing a circular hole and comparing the outputs with laboratory data on polystyrene (Section \ref{sec:Curvilinear_crack}). 
\subsection{Boundary Layer model} \label{sec:BoundaryLayer_inert}

\begin{figure}[hbt!]
\centering
\includegraphics[width=1\linewidth]{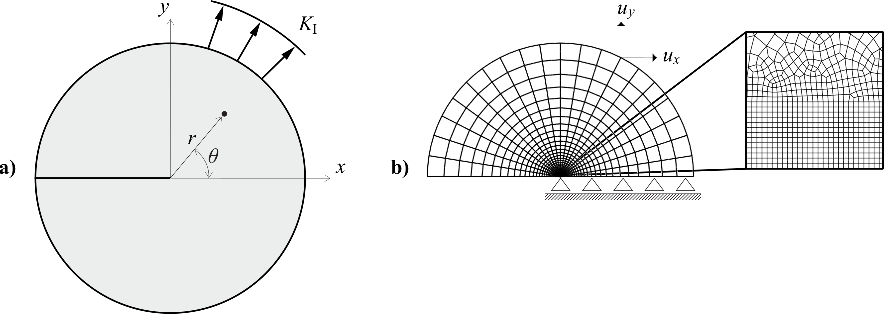}
\caption{Boundary layer model. (a) Geometry and loading conditions, and (b) finite element mesh, featuring details of the mesh near the crack tip.}
\label{fig:BL-GeometryMesh}
\end{figure}

First, we investigate fatigue crack growth behaviour under small-scale yielding conditions using a boundary layer formulation. To this end, as shown in Fig. \ref{fig:BL-GeometryMesh}, a circular domain containing a crack is considered. Only the upper half of the domain is modelled, taking advantage of symmetry. A remote, elastic $K_{I}$ field is prescribed by defining the displacement components of the nodes located in the outer boundary, as per the Williams expansion \citep{Williams1957}. Thus, considering a polar coordinate system ($r,\theta$) centred at the \textcolor{black}{initial} crack tip, the horizontal and vertical displacement components are:
\begin{equation}
\begin{aligned}
&u_x(r, \theta)=K_{I} \frac{1+\nu}{E} \sqrt{\frac{r}{2 \pi}} \cos{\frac{\theta}{2}}\big[3-4 \nu-\cos{\theta}\big]\\[3mm]
&u_y(r, \theta)=K_{I} \frac{1+\nu}{E} \sqrt{\frac{r}{2 \pi}} \sin{\frac{\theta}{2}}\big[3-4 \nu-\cos{\theta}\big]
\end{aligned}
\end{equation}
with $K_{I}$ being the stress intensity factor, which is defined as a sinusoidal function to capture the cyclic loading conditions
\begin{equation}
    K_I=K_{\text{m}}+ \dfrac{\Delta K}{2}\sin{2\pi f\,t} \hspace{5mm}\text{with}\hspace{5mm} K_{\text{m}}=\dfrac{\Delta K}{2}+\dfrac{R\,\Delta K}{1-R}
\end{equation}
where $f=1$ Hz denotes the load frequency, $K_{\text{m}}$ denotes the average value of the applied $K_I$ load, $\Delta K=K_{\text{max}}-K_{\text{min}}$ is the load range, and $R=K_{\text{min}}/K_{\text{max}}$ the load ratio. Note that, as the model is rate-independent, the value of $f$ has no effect on the predicted response; it merely parameterises $K_I(t)$ as a function of pseudo-time. \textcolor{black}{The remote $K_I$ field is prescribed with respect to the initial crack tip, and the boundary conditions are kept fixed during crack propagation. This is justified because the crack extension $\Delta a$ is negligible compared with the outer radius of the domain $R_o$ ($\Delta a/R_o \approx 5.3\times10^{-4}$), so the stress intensity factor at the propagating crack tip remains effectively equal to the applied value of $K_I$.} To discretise the circular area, we utilise 4,572 bilinear quadrilateral plane strain elements with full integration. To guarantee adequate resolution of the fracture process zone, the mesh undergoes refinement in the area of crack propagation, ensuring that the characteristic element length $h$ is small enough: $h < \ell/5.4$ \citep{Martinez-Paneda2018}. The assumed material properties read $E=210$ GPa, $\nu=0.3$, $G_c=16$ kJ/m$^2$, $\ell=0.0048$ mm, $\sigma_e=650$ MPa. In accordance with the literature \citep{Tanne2018,Kristensen2021}, we establish a reference stress intensity factor $K_0$ and fracture process zone length $L_f$:
\begin{equation}
    K_0=\sqrt{\dfrac{G_c E}{\left(1-\nu^2\right)}} \hspace{5mm}\text{and}\hspace{5mm}L_f = \frac{G_c \left( 1 - \nu^2 \right)}{E}
    \label{eq:ref_K0_Lf}
\end{equation}

\subsubsection{Parametric study}
\begin{figure}[hbt!]
\begin{subfigure}[t]{0.49\textwidth}
    \centering
    \includegraphics[width=0.99\linewidth,trim={0 0 0 0},clip]{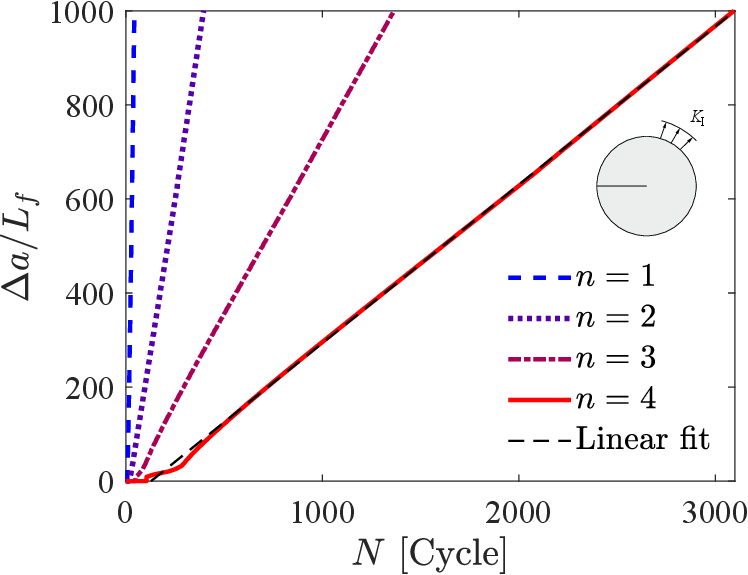}
    \caption{}
    \end{subfigure}
    \begin{subfigure}[t]{0.49\textwidth}
    \centering
    \includegraphics[width=1\linewidth,trim={0 0 0 0},clip]{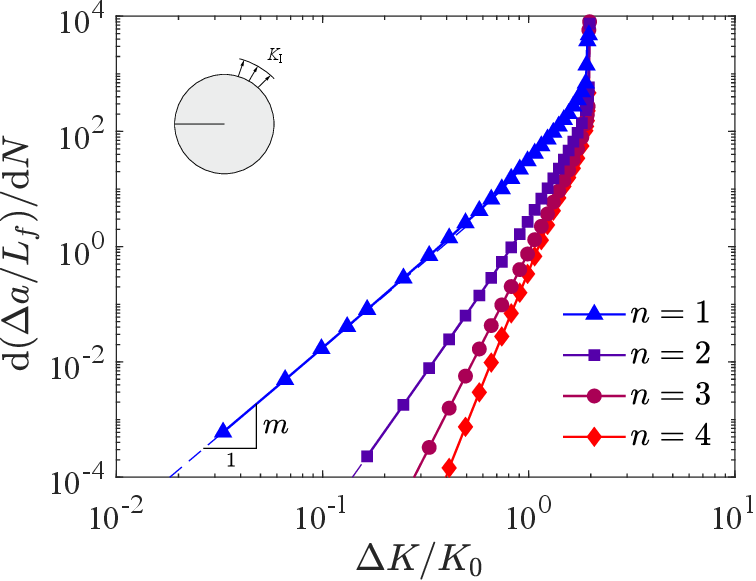}
    \caption{}
    \end{subfigure}
    \caption{Boundary layer model. Influence of the power exponent $n$ on (a) crack extension (b) the FCGR curve.}
    \label{fig:BL_n}
\end{figure}

We first perform a sensitivity analysis of the fatigue parameters introduced in Section \ref{Sec:FatigueDamage}. The investigation begins by analysing the significance of the power exponent $n$. The results, illustrated in Fig. \ref{fig:BL_n}a, are represented as normalized fatigue crack extension against the number of load cycles. These calculations are executed for a load range of $\Delta K/K_0=0.1$. From the results, it is evident that with a fixed number of cycles, an increase in the power exponent corresponds to smaller fatigue crack extension. Fig. \ref{fig:BL_n}a reveals that the curves can be fitted with a straight line to calculate the slope, which represents the crack growth rates. Fatigue crack growth rates (FCGR) for different stress intensity factor ranges $\Delta K$ and power exponent values $n$ are shown in Fig. \ref{fig:BL_n}b, which are displayed on a logarithmic scale. A linear trend is observed in the stable Paris regime. On surpassing this region, the crack growth rate escalates noticeably, signifying an unstable crack progression.
A clear relationship is observed between the value of $n$ and the Paris-law exponent $m$. As $n$ increases, fatigue crack growth rates show a heightened sensitivity to changes in the stress intensity factor range. As in the S-N curve analysis reported by \citet{Golahmar2023}, the exponent $n$ provides flexibility to reproduce the Paris-law slope for different materials. This link between the S-N and fatigue crack growth rate curves is demonstrated below. Notably, changes in the power exponent $n$ do not affect the final fracture, as all curves meet at the critical stress intensity factor $K_{Ic}$ of the material.

\begin{figure}[hbt!]
\centering
\begin{subfigure}[t]{0.43\textwidth}
    \centering
    \includegraphics[width=1\linewidth,trim={0 0 0 0},clip]{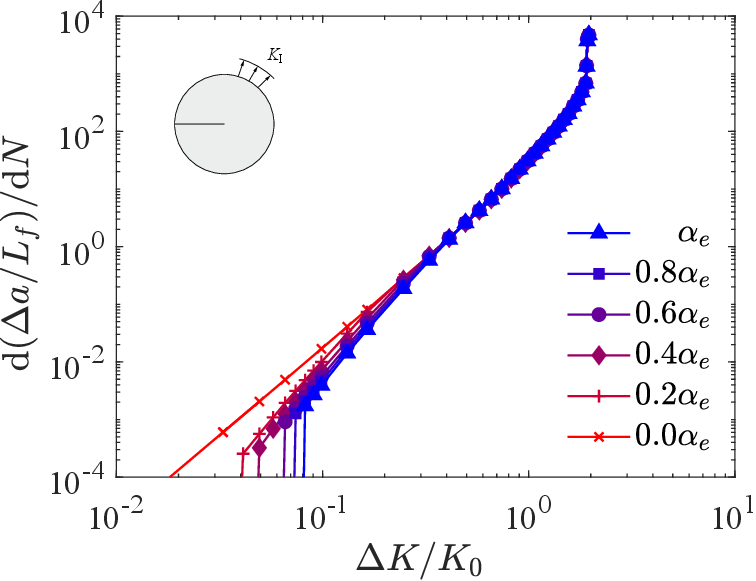}
    \caption{}
\end{subfigure}
\hspace{3mm}
\begin{subfigure}[t]{0.43\textwidth}
    \centering
    \includegraphics[width=1\linewidth,trim={0 0 0 0},clip]{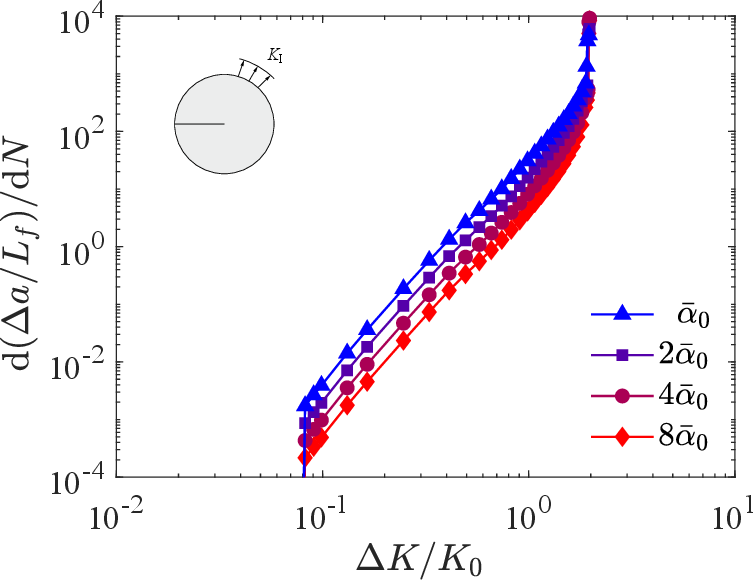}
    \caption{}
\end{subfigure}
\par\vspace{3mm}
\begin{subfigure}[t]{0.43\textwidth}
    \centering
    \includegraphics[width=1\linewidth,trim={0 0 0 0},clip]{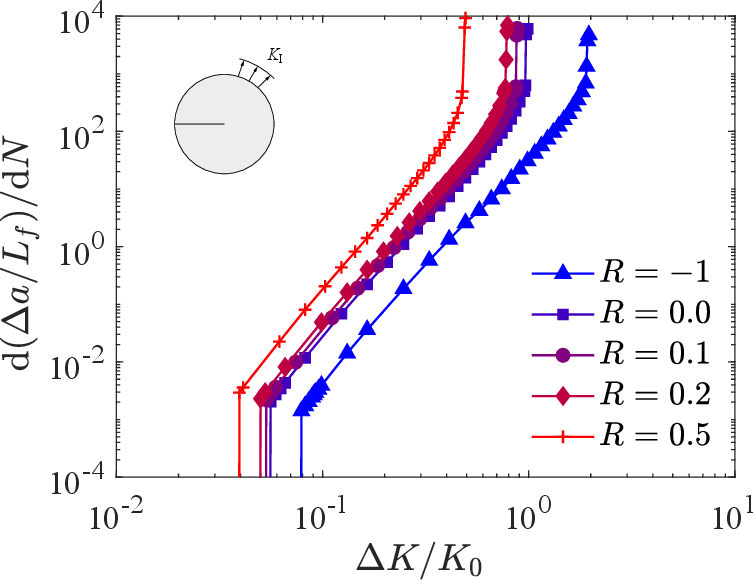}
    \caption{}
\end{subfigure}
\caption{Boundary \textcolor{black}{layer} model. Sensitivity of the FCGR curve with respect to: (a) the threshold $\alpha_e$, (b) fatigue model parameter $\bar{\alpha}_0$, and (c) load ratio $R$.}
\label{fig:BL_alphTE}
\end{figure}

The results of the parametric study evaluating the effects of $\alpha_e$, $\bar{\alpha}_0$, and $R$ on the FCGR curves are presented in Fig. \ref{fig:BL_alphTE}. As shown in Fig. \ref{fig:BL_alphTE}a, lowering the threshold parameter $\alpha_e$, defined in Eq. (\ref{eq:dalphB_3}) to account for the material's stress endurance limit, reduces the size of the nucleation/threshold region. This reduction is reflected in a lower threshold stress intensity factor \textcolor{black}{range, $\Delta K_{th}$}, below which the crack growth rate is low or negligible. Figure \ref{fig:BL_alphTE}b further shows that decreasing $\bar{\alpha}_0$ leads to higher FCGRs, particularly in the Paris region, without substantially affecting the two outer regions. Despite variations in the values of $\alpha_e$ and $\bar{\alpha}_0$, the slopes of the curves in the Paris region remain relatively constant. Finally, as illustrated in Fig. \ref{fig:BL_alphTE}c, the load ratio $R$ significantly affects all three regions of the FCGR curves. This behaviour is consistent with experimental observations \citep{Mettu1999, MIL1998}, which show a notable increase in the FCGR at a given $\Delta K$ as $R$ increases. In addition, both the point at which cracking becomes unstable and the threshold stress intensity factor, \textcolor{black}{range, $\Delta K_{th}$}, decrease with increasing $R$. This reduction can be attributed to the increase in the maximum applied cyclic load at higher load ratios, as given by $K_{\mathrm{max}}=\Delta K/(1-R)$.

\subsubsection{A link between S-N curve and Paris law}
\label{Sec:ParisToSN}

We first establish, analytically and numerically, a direct quantitative relationship between S-N behaviour and Paris-law crack growth. First, it is straightforward to show that the exponent in Basquin's law is the inverse of the exponent in Paris law. Consider, respectively, the two typical expressions for Basquin's law and Paris law (as provided, for example, in Fig. \ref{fig:intro}):
\begin{equation}\label{eq:BasquinParis}
    \Delta \sigma \left( N_f \right)^b = C_b \,\,\,\,\,\,\, , \,\,\,\,\,\,\, \frac{\text{d}a}{\text{d}N}=C \left( \Delta K \right)^m
\end{equation}
%
Considering that $\Delta K= Y \Delta \sigma \sqrt{\pi a}$, with $Y$ being a geometry factor, substituting into Paris law, and integrating over $\text{d}N$ and $\text{d}a$ one reaches
\begin{equation}
    \int_0^{N_f} \, \text{d} N= \frac{\left( \Delta \sigma \right)^{-m} }{C} \int_{a_i}^{a_f} \left( Y \sqrt{\pi a} \right)^{-m} \, \text{d}a
\end{equation}
\textcolor{black}{Assuming that the integration limits are independent of the applied stress range, the integral is constant with respect to} $\Delta \sigma$, implying $N_f \propto ( \Delta \sigma )^{-m}$ or, equivalently,  $b=1/m$, upon comparing with Basquin's law, Eq. (\ref{eq:BasquinParis})a. \textcolor{black}{This relationship is supported by evidence from several independent sources. For delamination in fibre-reinforced composites, the same link between S-N and Paris law behaviour has been established through damage mechanics and cohesive zone analyses, in agreement with experimental data \citep{Andersons2001,Allegri2012,Allegri2020,Davila2018,davila2020sn}. For instance, for the carbon/epoxy composite IM7/8552 under mode I loading ($R=0.1$), the S-N data give $1/b \approx 41$, and the corresponding Paris law prediction, $m \approx 41$ (in terms of $K$), agrees closely with measured delamination growth rates \citep{Allegri2020}. In ceramics, cyclic tests on 3Y-TZP zirconia give $1/b \approx 21$ for smooth specimens and $m \approx 21$ for growing cracks, both independent of the load ratio \citep{Liu1991a,Liu1991b}. Fibre bundle models of heterogeneous materials yield the same result, with both exponents governed by the local damage accumulation exponent \citep{Kun2008,Vieira2008}. In metallic components whose fatigue life is controlled by the growth of pre-existing defects, the S-N slope likewise follows from the Paris exponent \citep{Pugno2006,Shirani2012,Sakaguchi2020}. Finally, for the PMMA bone cement considered in Section~\ref{sec:CT_test}, the experimental S-N data give $1/b \approx 9$--$10$ \citep{Sheafi2017}, while the measured Paris exponent is $m = 9.25$ \citep{Sheafi2019}. Conversely, the relationship does not hold for smooth metallic specimens, where fatigue life is dominated by crack initiation \citep{Fleck1994,Pugno2006}, nor for ceramics with a pronounced rising R-curve, where natural flaws and long cracks grow differently \citep{Hartelt2013}.}\\

\begin{figure}[hbt!]
\begin{subfigure}[t]{0.49\textwidth}
    \centering
    \includegraphics[width=1\linewidth,trim={0 0 0 0},clip]{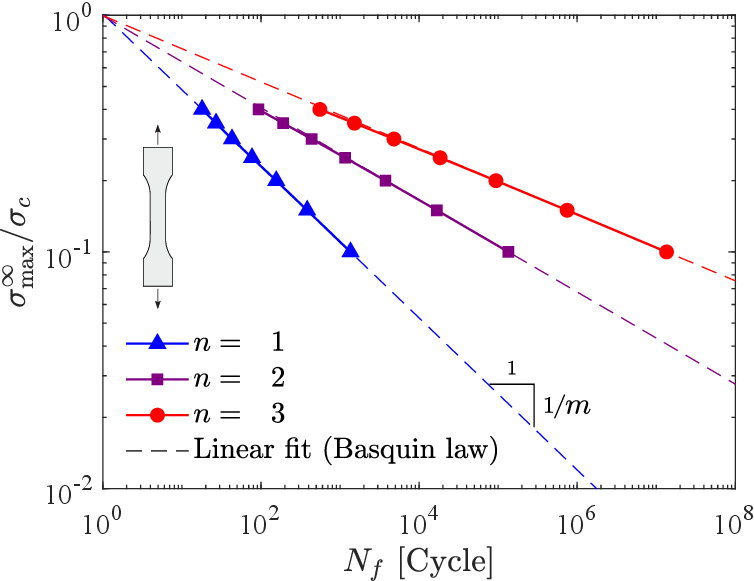}
    \caption{}
    \end{subfigure}
    \begin{subfigure}[t]{0.49\textwidth}
    \centering
    \includegraphics[width=1\linewidth,trim={0 0 0 0},clip]{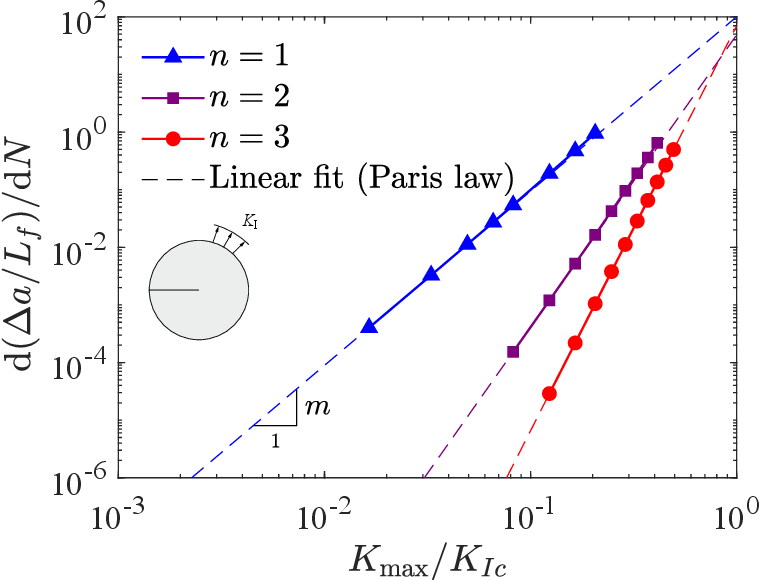}
    \caption{}
    \end{subfigure}
    \caption{A connection between fundamental fatigue phenomena: (a) S-N curve and (b) Paris law. Results have been obtained for $R=-1$ and $\alpha_e=0$.}
    \label{fig:Sn-2-Paris}
\end{figure}

This result is recovered by the present phase field fatigue model, which through its exponent $n$ provides a direct link to the slope of the S-N and Paris curves. To show this, calculations are conducted mimicking: (i) uniaxial cyclic tests on a smooth bar, and (ii) fatigue crack growth rate experiments on a sample containing a sufficiently long crack. For the former, a semi-analytical approach is employed, which makes use of the homogeneous solution to Eq. (\ref{eq:StrongFormPhi}). The fatigue parameters $n$ and $\bar{\alpha}_0$ are linked to the characteristics of the S-N curve, as detailed in Section~\ref{Sec:Calibration}. We consider three values of the fatigue exponent, $n=1$, $2$, and $3$, corresponding to $1/b=3$, $5$, and $7$, respectively. For the present analysis, a theoretical S-N curve is prescribed such that its extrapolation to $N_f=1$ intersects the stress axis at the material strength $\sigma_c$, as defined by Eq.~(\ref{eq:sigmac}). The parameter $\bar{\alpha}_0$ is then estimated from a representative stress-life pair in the linear portion of the S-N curve. For $n=1$, using $\sigma_{\mathrm{max}}^\infty/\sigma_c=1/3$ and $N_f=27$ yields $\bar{\alpha}_0=3/2$.
For the theoretical S-N curves considered here, at a fixed stress ratio, changes in $n$ are compensated by the corresponding Basquin fatigue life $N_f$, such that the estimated value of $\bar{\alpha}_0$ remains unchanged. The results, shown in Fig. \ref{fig:Sn-2-Paris}a, represent the (normalised) remote stress amplitude versus the number of load cycles to failure, depicted on a log-log plot. The calculated S-N curves display linear behaviour, and thus can be well approximated by Basquin's law, as shown in Fig. \ref{fig:Sn-2-Paris}a with solid lines.\\ 

Subsequently, we carry out fatigue crack growth (FCG) simulations using the above-described boundary layer formulation, maintaining the same fatigue material parameters as those in the smooth bar. Fig. \ref{fig:Sn-2-Paris}b showcases the numerical results, which reveal that the model naturally captures the expected linear behaviour (in a log-log plot) associated with Paris law. Inspection of both S-N curve and fatigue crack growth numerical results in Fig. \ref{fig:Sn-2-Paris} shows that the interlink between the slopes of the S-N curve and the Paris law regime is also naturally captured. Moreover, since this is achieved through the inclusion of fatigue damage exponent $n$ in the phase field formulation, the appropriate S-N curve or fatigue crack growth scaling is naturally integrated into a model input. Furthermore, as detailed in \ref{Sec:appendixA}, a damage mechanics approach can be adopted to establish a fully quantitative relationship between S-N curve and Paris law behaviour. That is, to establish the Paris law equation entirely upon material properties, load ratio $R$ and Basquin's law coefficients (see \ref{Sec:appendixA})
\begin{equation}
    \frac{\text{d}a}{\text{d}N}=C \left( \Delta K \right)^m = \frac{K_{Ic}^{2-1/b}}{\sigma_c^2 (1-R)^{1/b}} \left( \Delta K \right)^{1/b}
\end{equation}

\noindent where $K_{Ic}$ is the material fracture toughness and $\sigma_c$ the material fracture strength (or one-cycle intercept of the S-N curve). Combining this result with Eq. (\ref{eq:Calibration_5}) gives $m=2n+1$, demonstrating that the power-law fatigue damage accumulation exponent ($n$), calibrated directly from the S-N curve slope, also determines the Paris law exponent without independent calibration. The existence of a fully quantitative link between S-N curve and Paris law behaviour suggests that it should be possible to develop a model that can be calibrated against one of these two types of experiments and used to predict the other. The ability of our phase field model to achieve this is demonstrated in Section \ref{sec:CT_test} below, through comparison with experiments on PMMA.

\subsection{From S-N curves to compact tension testing: comparison with experiments on PMMA} 
\label{sec:CT_test}

\begin{figure}[hbt!]
    \centering
    \includegraphics[width=0.8\textwidth]{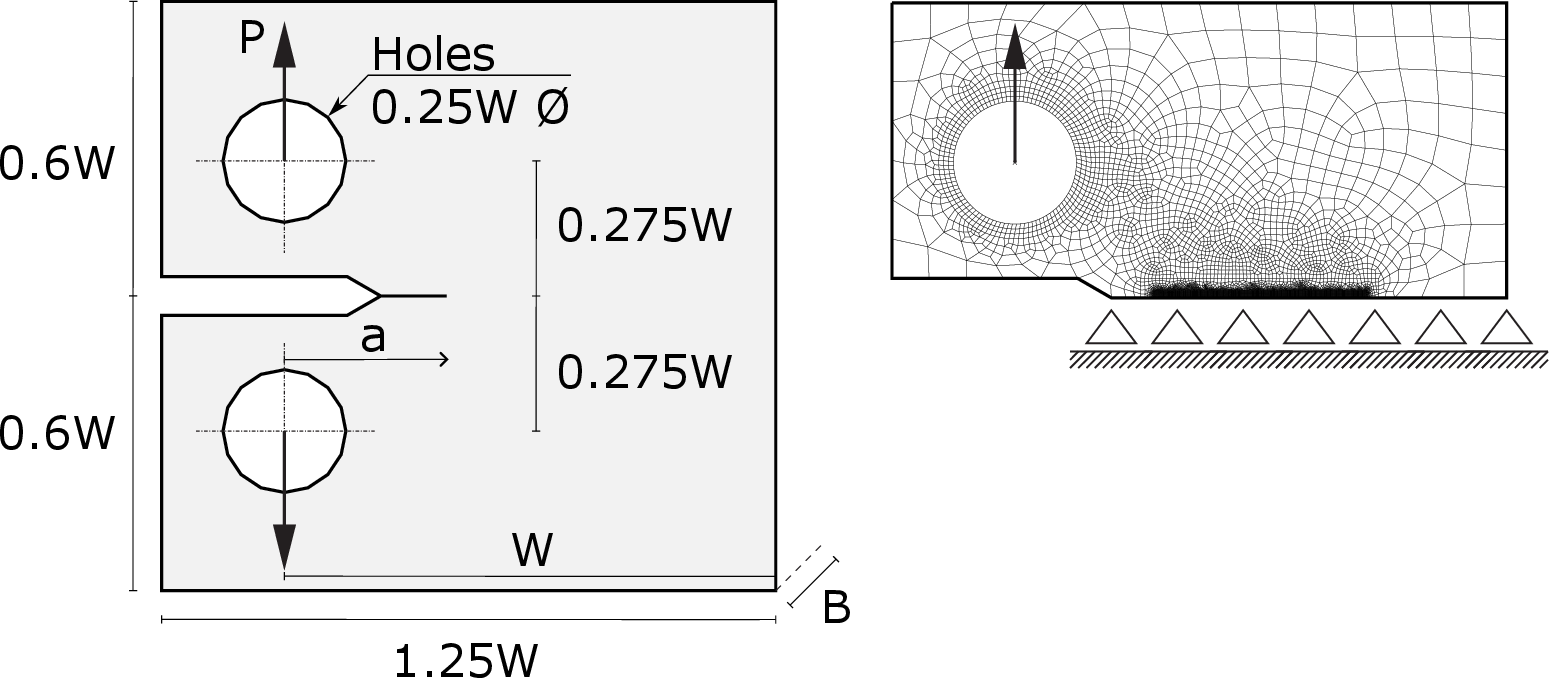}
    \caption{Compact tension (CT) test. Geometry, boundary conditions and finite element mesh.}
    \label{fig:CT-sketch}
\end{figure}

We next assess whether fatigue crack growth rates can be predicted from S-N data. To this end, uniaxial and compact tension (CT) literature experiments on PMMA are used as a benchmark. Specifically, we follow the work by \citet{Sheafi2017,Sheafi2019} on PMMA bone cement (SmartSet GHV brand). The configuration of the CT test, displayed in Fig. \ref{fig:CT-sketch}, mimics the experimental setup, with $W=32$ mm and $B=3$ mm \citep{Sheafi2019}. Only half of the geometry is considered, leveraging symmetry conditions. The computational domain comprises 223,425 bilinear quadrilateral plane strain elements with full integration. As shown in Fig. \ref{fig:CT-sketch}, the mesh is refined along the expected crack growth region, with the characteristic element length being at least ten times smaller than $\ell$. The CT samples undergo cyclic load variations with the maximum load $P_{\mathrm{max}}=20$ N and the load ratio $R=0.1$. The change in the stress intensity factor is estimated as \citep{Tada1973}
\begin{equation}
    \Delta K=\frac{\Delta P}{B \sqrt{W}} \frac{(2+a/W)}{(1-a/W)^{3 / 2}}\left(0.886+4.64 \left(\frac{a}{W}\right)-13.32 \left(\frac{a}{W}\right)^2+14.72 \left(\frac{a}{W}\right)^3-5.6 \left(\frac{a}{W}\right)^4\right)
\end{equation}
\noindent and a 7-point incremental polynomial method is used to determine fatigue crack growth rates, as advised by the ASTM E647 standard \citep{ASTM2008}. 

\begin{figure}[hbt!]
\begin{subfigure}[t]{0.49\textwidth}
    \centering
    \includegraphics[width=1\linewidth,trim={0 0 0 0},clip]{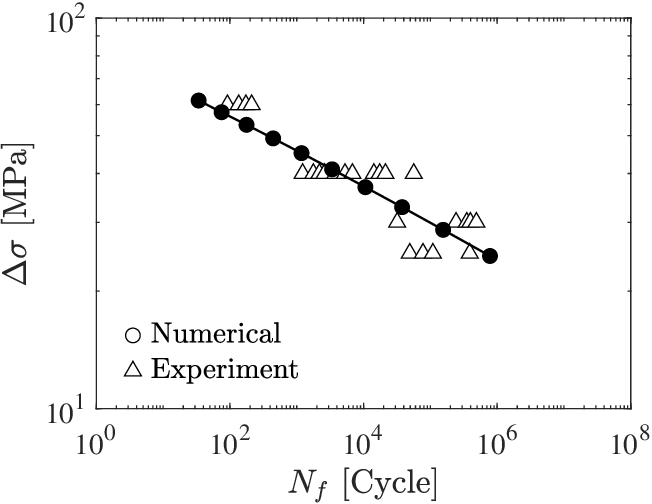}
    \caption{}
    \end{subfigure}
    \begin{subfigure}[t]{0.49\textwidth}
    \centering
    \includegraphics[width=1\linewidth,trim={0 0 0 0},clip]{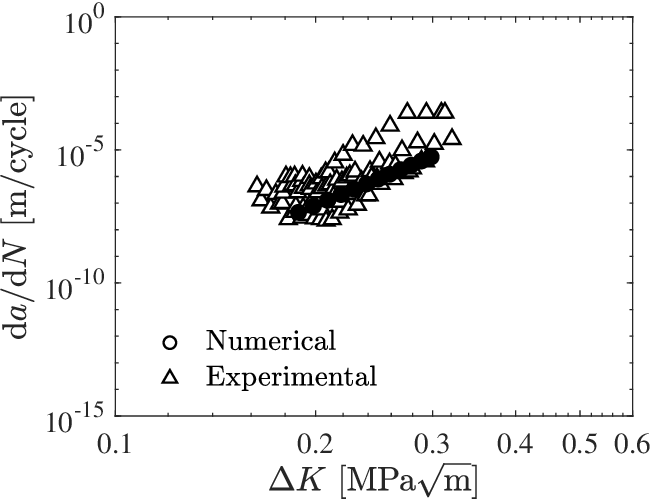}
    \caption{}
    \end{subfigure}
    \caption{Experimental validation. (a) Numerical and experimental S-N curve obtained from smooth cylindrical samples \citep{Sheafi2017}, and (b) numerical and experimental FCGR curve obtained from compact tension (CT) tests \citep{Sheafi2019}. The material studied is PMMA bone cement (SmartSet GHV brand).}
    \label{fig:CT-FCGR}
\end{figure}

Typical PMMA properties are adopted: Young’s modulus $E=2.1$ GPa, Poisson’s ratio $\nu=0.3$, and tensile strength $\sigma_c=41$ MPa \citep{Nguyen1997}. The critical energy release rate is taken to be equal to $G_c=0.156$ kJ/m$^2$ based on fracture toughness measurements reported by \citet{Nguyen1997}. As per the relationship given in Eq. (\ref{eq:sigmac}), this implies a phase field length scale equal to $\ell=0.073$ mm. The fatigue properties are obtained exclusively from the uniaxial cyclic experiments. The model parameters $n$ and $\bar{\alpha}_0$ are directly associated with the slope and intercept of the S-N curve and, based on the results shown in Fig. \ref{fig:CT-FCGR}a, are estimated to be $n = 4.5$ and $\bar{\alpha}_0 = 6.56$. Similarly, the fatigue endurance limit is established as $\sigma_e = 10$ MPa. As shown in Fig. \ref{fig:CT-FCGR}a, these choices deliver an excellent fit to the uniaxial cyclic tests by Sheafi and Tanner \citep{Sheafi2017} on homogeneous samples subjected to fully-reversed cyclic loading ($R = -1$).\\

We then conduct virtual CT experiments to determine whether the fatigue properties calibrated from the S-N data reproduce the experimental $\text{d}a/\text{d}N$ vs $\Delta K$ response. As shown in Fig. \ref{fig:CT-FCGR}b, the agreement is very good, showcasing the ability of the model to capture both the scaling and the magnitude of the Paris law response, in agreement with theory (\ref{Sec:appendixA}) and experiments \textcolor{black}{on PMMA. While the ability to quantitatively link S-N curves and Paris law behaviour represents an important finding, its generality remains to be established, particularly given the scarcity of experimental datasets reporting both S-N and fatigue crack growth behaviour for the same brittle material}. 

\subsection{Generalising the Kitagawa-Takahashi diagram} 
\label{sec:Size_effect}

The Kitagawa-Takahashi diagram is widely used to determine the critical crack size below which failure will not occur. As shown in Fig. \ref{fig:intro}c, it is an extension of the popular transition flaw size analysis used in static fracture, where the failure stress is plotted as a function of the crack length and the critical crack size is established at the intersection between strength and toughness-dominated failure regimes; i.e., as a function of the material's toughness and fracture stress: $a_c = K_{Ic}^2/(\pi \sigma_c^2)$. In the case of cyclic loading, the Kitagawa-Takahashi diagram defines the durability envelope for the scenario of infinite life, taking as critical stress the endurance limit \textcolor{black}{$\Delta\sigma_e$} and as reference toughness the fatigue stress intensity factor threshold \textcolor{black}{$\Delta K_{th}$}. Hence, the critical crack length below which fatigue failure will not occur is defined as \textcolor{black}{$a_c = \Delta K_{th}^2/(\pi \Delta\sigma_e^2)$}. While useful, the infinite life limit is often too conservative for engineering design and, as a result, extensive experimental campaigns are often conducted on samples with different crack lengths spanning the small-defect to long-crack regimes, so as to establish a failure envelope for a specific number of cycles \citep{Ciavarella2006}. Our model has already been shown to quantitatively link the limiting cases of defect-free (S-N curve) and long-crack (Paris-law) fatigue. Here, we explore its ability to describe the short-to-long crack regime and thus generalise the Kitagawa-Takahashi diagram to finite life. That is, to reproduce the static and infinite life failure envelopes and predict fatigue lives for any choice of crack size and applied load - from input fatigue parameters that can be obtained from tests on smooth samples (S-N data).\\

\begin{figure}[hbt!]
    \centering
    \includegraphics[width=1\textwidth]{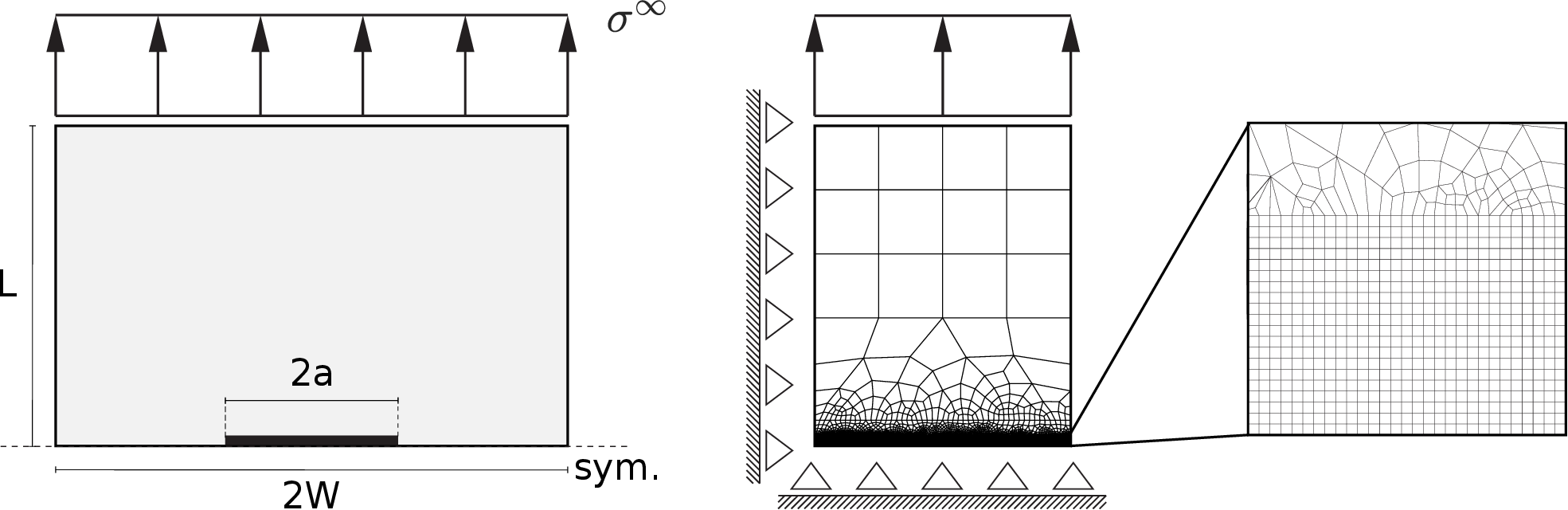}
    \caption{Internal crack of varying length in a finite plate under uniform cyclic remote stress loading. Geometry, boundary conditions and finite element mesh.}
    \label{fig:Plate-sketch}
\end{figure}
As sketched in Fig. \ref{fig:Plate-sketch}, the analysis is conducted on a plate of dimensions $L=4W=4$ mm containing a pre-existing centre crack of length $2a$. This boundary value problem has been previously used to show that phase field models can naturally capture the transition from strength- to toughness-dominated failures as the initial crack length is increased, due to the link between the phase field length scale and the material strength \citep{Tanne2018,Kristensen2021}. We take advantage of symmetry and model only one quarter of the domain (see Fig. \ref{fig:Plate-sketch}), varying the initial crack half-length $a$ from $0.002W$ to $0.512W$. The remote load is imposed as a fully-reversed cyclic remote stress fluctuation to the top edge of the plate. The material properties are assumed to be $E=210$ GPa, $\nu=0.3$, $G_c=50$ kJ/m$^2$, $\ell=0.02$ mm, $\sigma_e=250$ MPa, $n=1.0$, and $\bar{\alpha}_0=1.0$. The plate is discretised using 12,302 bilinear quadrilateral plane stress elements with full integration. Following \citet{Tada1973}, the relationship between the applied remote stress $\sigma^{\infty}$ and the associated energy release rate $G$ is given by
\begin{equation}
     \sigma^{\infty}=\frac{1}{Y}\sqrt{\frac{E G}{\pi a}}\hspace{7mm}\text{with}\hspace{7mm} Y=\left(\sec \frac{\pi a}{2 W}\right)^{1 / 2}\left[1-0.025\left(\frac{a}{W}\right)^2+0.06\left(\frac{a}{W}\right)^4\right]
\end{equation}

\begin{figure}[hbt!]
\centering
\includegraphics[width=0.8\linewidth]{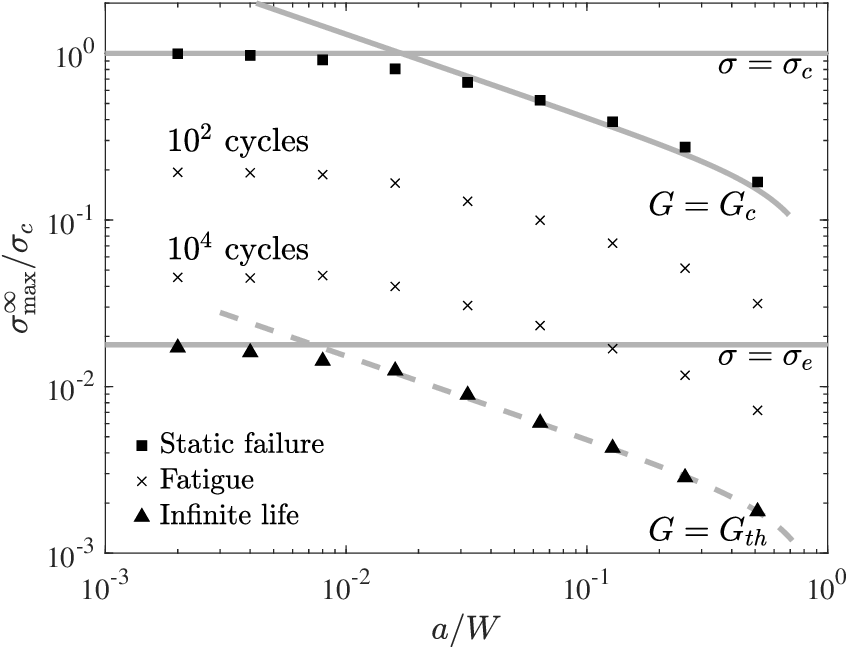}
\caption{Failure envelopes obtained for the case of static loading, infinite life (also known as Kitagawa-Takahashi diagram) and two choices of number of cycles to failure (10$^2$ and 10$^4$). The model predictions (symbols) accurately capture the static and infinite life limits while also enabling the determination of fatigue lives for arbitrary choices of crack length and applied load. The $G = G_{th}$ curve in the toughness-oriented region is fitted to the numerical results.}
\label{fig:Plate-KT}
\end{figure}

The results are presented in Fig. \ref{fig:Plate-KT}, in terms of maximum remote stress, normalised by the static material strength, versus the normalised crack half-length. Symbols represent results from the present phase field model, while lines denote strength and toughness failure curves. It can be seen that the model captures the key features. For the case of static loading, numerical predictions align well with the Griffith criterion when evaluating larger cracks and smoothly move to a strength-based failure as the crack size falls below the critical flaw size. This result, which is in agreement with phase field fracture literature \citep{Tanne2018,Kristensen2021}, showcases the ability of phase field fracture models to predict failures across any arbitrary choice of crack length, beyond the regimes of validity of fracture mechanics, as a result of the incorporation of the material strength concept \textit{via} the phase field length scale. The model is also capable of bridging strength and toughness criteria for the case of cyclic loading, as showcased with the infinite life results; numerical results follow the $\sigma=\sigma_e$ line for sufficiently small cracks and naturally evolve towards the $G=G_{th}$ curve as the crack becomes larger than the transition flaw size for infinite life. The results obtained for the finite life regime, specifically $10^2$ and $10^4$ cycles, show similar trends and show how the critical crack size evolves as a function of the number of cycles. Thus, the model not only enables quantifying fatigue life for any choice of applied load and crack length but also can be used to determine the critical crack size as a function of the number of cycles, from fatigue properties established from smooth samples.

\subsection{Curvilinear crack growth prediction} \label{sec:Curvilinear_crack}

\begin{figure}[hbt!]
    \centering
    \includegraphics[width=0.6\textwidth]{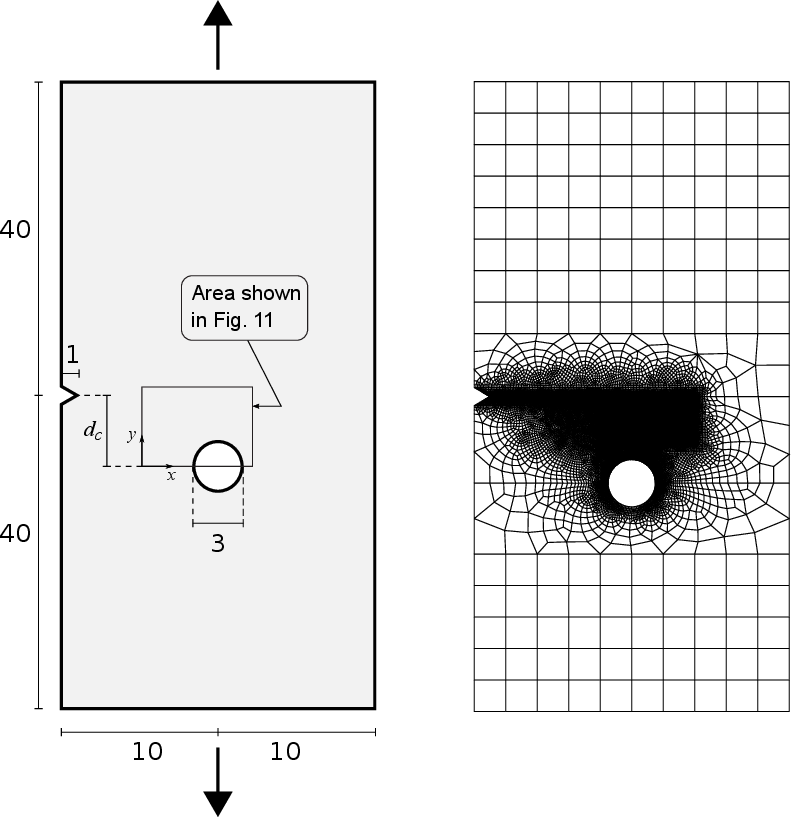}
    \caption{Notched rectangular plate with a hole. Geometry (with dimensions in mm), loading conditions and finite element mesh. $d_c$ is the vertical distance from the hole centre to the location of the initial defect.}
    \label{fig:Hole4}
\end{figure}

Our final case study assesses the potential of the model in predicting complex crack trajectories, as they arise under mixed mode loading conditions. The finite element analysis mimics the experiments conducted by \citet{Chudnovsky1987} on single-edge-notched samples of polystyrene. The dimensions of these samples (in mm) are illustrated in Figure \ref{fig:Hole4}. In each of these samples, a circular hole is strategically placed at different distances ($d_c=2.5$, $3.5$, $4.5$, and $5.5$ mm) from the centre of the hole to the location of the initial defect. This configuration probes the interaction between the stress concentration induced by the hole and the approaching crack. According to \citet{Chudnovsky1987}, crack growth in the material tested involves the formation of a distinct damage zone, marked by the emergence of crazes. Importantly, the size of this damage zone is considerably less than the geometric factor of the problem, particularly the diameter of the hole. The presence of a hole affects the stress field to a distance approximately equivalent to its diameter. A hole ahead of the crack tip is therefore expected to deflect the crack path locally. A summary of the test data is reported in the work by \citet{Rubinstein1991}.

Simulations were performed applying both remote stress and strain amplitudes (with a load ratio of $R=0.1$), enabling a comparison between load-controlled and displacement-controlled numerical experiments. In the case of load-controlled tests, a maximum remote stress amplitude of $15$ MPa was reported, as per the experimental work \citep{Chudnovsky1987}. Mimicking the experiments, when the crack tip approached the active zone (area shown in Fig. \ref{fig:Hole4}), the load was appropriately reduced to accurately capture the impact of the hole on crack deflection. The extent of this load reduction was not detailed in \citet{Chudnovsky1987}, leading us to assume a maximum remote stress amplitude of $10$ MPa at this stage. As for the displacement-controlled tests, we assume a maximum remote displacement amplitude of $0.55$ mm, resulting in a remote stress amplitude of $15$ MPa. Typical polystyrene properties are adopted; namely, $E=2.0$ GPa, $\nu=0.3$, $G_c=14$ kJ/m$^2$, $\sigma_e=40$ MPa, as per the data reported \citep{Chudnovsky1987,Chudnovsky1990,Li1996}. In addition, we assume the fatigue parameters of $n=1.0$ and $\bar{\alpha}_0=0.1$. The computational domain is comprised of 223,838 bilinear quadrilateral plane strain elements with full integration. To ensure adequate resolution of the fracture process zone during crack propagation, a mesh refinement is employed in the active region. \textcolor{black}{Since the focus here is on crack trajectories, $\ell$ is treated as a regularisation parameter, chosen small relative to the hole, rather than being determined from Eq.~(\ref{eq:sigmac}).} The characteristic element length is chosen to be \textcolor{black}{4 to 6} times smaller than the phase field length scale parameter, $\ell=0.06$ mm\textcolor{black}{, thus resolving the \texttt{AT1} damage band (of width $4\ell$; \citealp{Pham2011})}.

\begin{figure}[H]
\begin{subfigure}[t]{0.49\textwidth}
    \centering
    \includegraphics[width=1\linewidth,trim={0 0 0 0},clip]{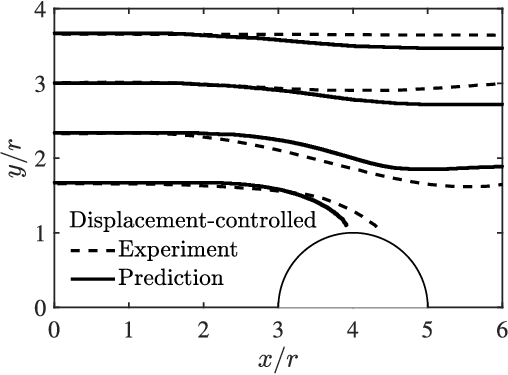}
    \caption{}
    \end{subfigure}
    \begin{subfigure}[t]{0.49\textwidth}
    \centering
    \includegraphics[width=1\linewidth,trim={0 0 0 0},clip]{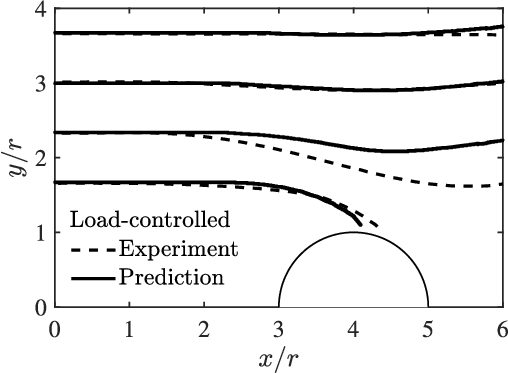}
    \caption{}
    \end{subfigure}
    \caption{Virtual and experimental crack path trajectories from single edge notched polystyrene plates: (a) displacement-controlled, and (b) load-controlled tests.}
    \label{fig:Hole-Crackpath}
\end{figure}

Figure \ref{fig:Hole-Crackpath} compares the predicted and experimental crack trajectories. This figure displays four experimental crack paths and their corresponding numerical predictions, which have been normalized by the hole radius, within the effective area (refer to Fig. \ref{fig:Hole4}). The simulations accurately capture the impact of the hole on the incoming crack trajectory. As the vertical distance between the hole and the notch diminishes, the influence of the hole intensifies, leading to a rotation of the damage zone and a subsequent alteration in its form. Three scenarios of crack-hole interaction are reproduced: (i) crack attraction ($y/r=1.67$), (ii) both attraction and repulsion ($y/r=2.33$ and $3.00$), and finally, (iii) cases where the hole does not visibly influence the crack path. The inclusion of the fatigue threshold coefficient is essential to capture the experimental trends and prevent secondary cracking from forming near the hole. Thus, this case study emphasises the importance of the endurance coefficient in phase field fatigue formulations and showcases the ability of the model to capture complex fatigue crack trajectories. 

\section{Conclusions} 
\label{Sec:Conclusions}

A generalised phase field fatigue formulation is presented to capture S-N curve behaviour, the Paris law regime, and the short-to-long crack transition. Key features of the model include an endurance threshold and fatigue damage exponent $n$, which can be directly linked to the slope of S-N and Paris law curves. The model is implemented within a finite element framework aimed at delivering predictions over arbitrary fatigue lives by exploiting \textcolor{black}{a power-law damage accumulation strategy} and a quasi-Newton (BFGS) monolithic solution scheme. The ability of the model to provide a generalised treatment of fatigue damage, spanning any choice of crack length, applied load and crack trajectory, is assessed through: (i) the analysis of fatigue crack growth rates for long cracks exposed to a cyclic remote $\Delta K$ (boundary layer model), (ii) the comparison across S-N and fatigue crack growth rate predictions, (iii) the prediction of compact tension fatigue crack growth experiments in PMMA from S-N curve data, (iv) the analysis of a plate containing centre cracks of different lengths and subjected to varying cyclic loads, and (v) the simulation of crack deflection in a defect-containing polystyrene plate and its comparison with experiments. Key findings of this study include:
\begin{itemize}    
\item The endowment of phase field fatigue models with a fatigue damage exponent allows the material's fatigue damage scaling to be incorporated directly into the model, as an input parameter. That is, without the need for any fitting or recalibration, providing a physical basis for phase field fatigue model parameters.\\

\item The model is able to establish a link between S-N curve data and the Paris law regime. As demonstrated through theoretical analysis and a comparison with experiments on PMMA, both the power-law scaling and the absolute crack growth rates can be captured solely from uniaxial tests on smooth samples.\\

\item The model captures the transition flaw size effect, reconciling strength- and toughness- criteria for static and fatigue fracture. This enables generalising the Kitagawa-Takahashi diagram to finite life; i.e., to predict fatigue failures from arbitrary choices of applied load and crack length, spanning the uncracked, short-crack and long-crack regimes.\\

\item The model shows excellent agreement with experimental data spanning uniaxial cyclic tests, compact tension crack growth and complex crack deflection patterns in samples containing misaligned defects. The fatigue endurance coefficient of the model is shown to be essential to prevent the nucleation of unphysical secondary cracks. 
\end{itemize}

\section*{Acknowledgements}
\label{Acknowledge of funding}
\noindent A. Golahmar acknowledges financial support from Vattenfall Offshore Wind and Innovation Fund Denmark (grant 0153-00018B). C.F. Niordson acknowledges financial support from Independent Research Fund Denmark (grant 3105-00121B). E. Mart\'{\i}nez-Pa\~neda acknowledges financial support from UKRI's Future Leaders Fellowship programme [grants MR/V024124/1, MR/V024124/2 and UKRI4724].

\begin{appendix}
\section{A quantitative, analytical link between the S-N curve and Paris law}
\label{Sec:appendixA}

\noindent Here, details are provided of an analytical derivation that establishes a direct, quantitative relationship between S-N curve behaviour and Paris law crack growth. To this end, a damage mechanics paradigm is adopted \citetext{\textcolor{black}{\citealp{Allegri2020}}; \citealp{simo1989strain,Andersons2001,davila2020sn,wisnom2027introduction}}, whereby a scalar variable $D$ dictates the degree of damage ahead of an evolving crack tip (where $D=1$). We establish a general Cartesian coordinate system $(X,Y)$, and two local coordinate systems, centred at the crack tip, a Cartesian one $(x,y)$ and a polar one $(r,\theta)$. Attention is restricted to the relevant stress component, the mode I opening tensile stress component $\sigma_{yy}(r,\theta=0^\circ)$, which is henceforth denoted $\sigma$ for simplicity. \\

At the point of static crack growth, the mode I stress intensity factor equals the material fracture toughness $K=K_{Ic}$ and the tensile (opening) crack tip stress equals the material strength $\sigma=\sigma_c$, such that both the fracture and strength failure criteria are simultaneously satisfied. For analytical tractability, let us assume that the maximum tensile stress is uniform within the damage (or fracture) process zone. Then, the static fracture condition allows us to establish a characteristic stress scale for the fracture process zone, which is assumed to scale linearly with the applied maximum stress intensity factor. Accordingly, the distribution of the maximum opening stress within the damage process zone ($0 \leq D \leq 1$), along the extended crack path ($r, \theta=0^\circ)$, is given by,
\begin{equation} \label{eq:Sigmar}
    \sigma (r) = K \frac{\sigma_c}{K_{Ic}}  \,\,\,\,\,\,\,\,  0 \leq r \leq r_c
\end{equation}

\noindent with $r_c$, the characteristic length of the fracture process zone, taken as
\begin{equation}
    r_c =
    \left(\frac{K_{Ic}}{\sigma_c}\right)^2,
    \label{eq:rc}
\end{equation}
corresponding to a process zone length of the general form $r_c=M(K_{Ic}/\sigma_c)^2$ with $M=1$, as in damage models of the Hillerborg-type, widely used for quasi-brittle materials \citep{hillerborg1976analysis,turon2007engineering}.\\

Now, let us consider the steady state propagation of a crack of length $a$, as assumed in Paris law, where the crack is assumed to advance self-similarly at a rate $\text{d}a/\text{d}N \propto (\Delta K)^m$, with $N$ being the number of cycles and $m$ a material constant. Then, the distance from the crack tip along the propagating direction, $r$, can be related to the crack length $a$, which depends on the number of cycles, and a fixed material coordinate in the specimen $X$;
\begin{equation}\label{eq:rXa}
    r = X - a (N)
\end{equation}

The evolution of damage in a crack propagating at steady state is described by a damage distribution $D(r)$ that travels with the crack tip. We are interested in obtaining the steady state damage profile $D(r)$, which will be equal to 1 at the crack tip ($D(r=0)=1$) and becomes equal to 0 at the outer boundary of the damage process zone ($D(r=r_c)=0$). Considering Eq. (\ref{eq:rXa}), at a fixed material point, the variation of $D$ with the number of cycles is given by,
\begin{equation}\label{eq:dDdN}
    \frac{\text{d} D}{\text{d} N} = \frac{\text{d} D}{\text{d}r} \frac{\text{d}r}{\text{d}N} = - \frac{\text{d}D}{\text{d}r} \frac{\text{d}a}{\text{d}N}
\end{equation}

Under cyclic loading, the local damage rate evolves according to Miner's rule ($D=\sum_i n_i / N_i$), which in incremental form can be expressed as $\text{d}D=\text{d}N/N(\sigma)$ or, equivalently,
\begin{equation}\label{eq:Miner}
    \frac{\text{d}D}{\text{d}N} = \frac{1}{N \left( \sigma  \right)}
\end{equation}
\noindent The accumulation of damage, as described by Miner's rule, depends on the local stress level, which is assumed to be uniform within the process zone. Substituting into Eq. (\ref{eq:dDdN}) renders,
\begin{equation}\label{eq:dD}
    \text{d}D =- \frac{1}{N \left( \sigma  \right)} \frac{\text{d}N}{\text{d}a} \text{d} r
\end{equation}

It remains to define a relationship between the number of cycles to failure and the applied stress, $N \left( \sigma  \right)$. Here is where the link with the S-N curve comes in. S-N curves are typically described by Basquin's law, a relationship of the type $\Delta \sigma (N)^b = C_b$ - see Fig. \ref{fig:intro}a. Considering that at $N=1$, $\sigma=\sigma_c$, and taking into account the definitions of $\Delta \sigma=\sigma_{\mathrm{max}}-\sigma_{\mathrm{min}}$ and $R=\sigma_{\mathrm{min}}/\sigma_{\mathrm{max}}$, Basquin's law can be expressed as,
\begin{equation}
    \sigma_{\mathrm{max}}  = \sigma_c \left( N \right)^{-b}
\end{equation}

\noindent where $\sigma_{\mathrm{max}} \equiv \sigma$. Substituting into Eq. (\ref{eq:dD}), integrating along the direction of crack propagation over the damage process zone, and noting that $D(r_c)=0$, one reaches
\begin{equation}
    D (r) = \frac{\text{d} N}{\text{d} a} \int_r^{r_c} \frac{1}{N \left( \sigma \right)} \, \text{d} \mathfrak{r} = \frac{\text{d}N}{\text{d}a} \int_r^{r_c} \left( \frac{\sigma}{\sigma_c} \right)^{1/b} \, \text{d} \mathfrak{r} 
\end{equation}

Substituting the stress distribution (\ref{eq:Sigmar}), where $K \equiv K_{\text{max}}$, and operating, the evolution of $D$ over the process zone is obtained as:
\begin{equation}
    D (r) = \frac{\text{d} N}{\text{d} a} \left(  \frac{K_{\text{max}}}{K_{Ic}}\right)^{1/b} \left( r_c - r \right)
\end{equation}

Finally, imposing the crack tip condition $D(r=0)=1$, noting the definition of $r_c$, Eq. (\ref{eq:rc}), and re-arranging for the crack growth rate yields,
\begin{equation}
    \frac{\text{d} a}{\text{d} N} =\left( \frac{K_{Ic}}{\sigma_c} \right)^2 \left(  \frac{K_{\text{max}}}{K_{Ic}}\right)^{1/b} = \frac{K_{Ic}^{2-1/b}}{\sigma_c^2 (1 - R)^{1/b}} \left( \Delta K \right)^{1/b} 
\end{equation}

The comparison to Paris law, $\text{d}a/\text{d}N=C \left( \Delta K \right)^m$, enables defining the Paris law coefficients as a function purely of Basquin's law, the load ratio and static fracture properties: 
\begin{equation}\label{Eq:mC}
    m = \frac{1}{b} \,\,\,\,\, \,\,\,\,\,\, , \,\,\,\,\,\, \,\,\,\,\,\, C = \frac{K_{Ic}^{2-1/b}}{\sigma_c^2 (1- R)^{1/b}} 
\end{equation}

\noindent thus eliminating the need for independent empirical fitting of the Paris law coefficients. It can also be seen that the derivation naturally recovers the relationship between the slopes of the S-N and Paris curves, as obtained through simple scaling arguments in Section \ref{Sec:ParisToSN}. The accuracy with which both the slope and magnitude of the fatigue crack growth rate can be predicted from S-N data (and \textit{vice versa}) depends on the adopted damage-mechanics model, including the assumed distributions of $D$ and $\sigma$ within the process zone and process zone length $r_c$. As shown in Section \ref{sec:CT_test}, the present phase field fatigue model appears to quantitatively capture both S-N curve and Paris law behaviour on PMMA. \textcolor{black}{It should be noted that the derivation assumes that both fatigue crack initiation and growth are governed by the same damage accumulation mechanism within the process zone, an assumption appropriate for brittle and quasi-brittle solids.}

 \section{Numerical implementation} 
\label{Sec:Numerical}
In this section, we provide the details of the numerical implementation, which begin with the finite element discretization. This is followed by the formulation of the residuals and the stiffness matrices\textcolor{black}{, and the solution sequence}.

\subsection{Finite element discretization} \label{sec:Discretization}
By employing Voigt notation and assuming \textcolor{black}{plane strain or plane stress conditions}, the primary variables of the problem are discretized using nodal values. These variables include $\textbf{u}_{i}=\left\{u_x, u_y\right\}^{\mathsf{T}}_{i}$ and $\phi_{i}$ at node $i$. The discretization of these variables can be expressed as:
\begin{equation}\label{eq:Discret}
    \mathbf{u}=\sum_{i=1}^m \bm{N}_i^u \mathbf{u}_i  \hspace{10mm}\text{and}\hspace{10mm}  \phi=\sum_{i=1}^m N_i \phi_i
\end{equation}
where $m$ represents the total number of nodes for each element. $N_i$ denotes the shape functions associated with node $i$, and $\bm{N}_i^u$ represents the shape function matrix. The shape function matrix $\bm{N}_i^u$ is a diagonal matrix where the shape function $N_i$ is placed on its diagonal elements. Accordingly, the discretization of the related gradient quantities can be expressed as follows:
\begin{equation} \label{eq:GradDiscret}
    \bm{\varepsilon}=\sum_{i=1}^m \bm{B}^u_i \mathbf{u}_i \hspace{10mm}\text{and}\hspace{10mm}  \nabla \phi=\sum_{i=1}^m \mathbf{B}_i \phi_i
\end{equation}
where $\bm{B}_{i}^u$ represents the strain-displacement matrix, while $\mathbf{B}_{i}$ is a vector that consists of the spatial derivatives of the shape functions.
\subsection{Residuals and stiffness matrices} \label{sec:RHS_K}
By employing the finite element discretization described in (\ref{eq:Discret}) and (\ref{eq:GradDiscret}), and taking into account that (\ref{eq:VWP}) must hold for any admissible variations of the virtual quantities $\delta{\square}$, the corresponding residuals can be derived as follows:
\begin{equation}
\begin{split}
    \mathbf{r}_{i}^u=&\int_{\Omega} \big[g(\phi)+k\big] {(\bm{B}_{i}^{u})}^{\mathsf{T}} \bm{\sigma_{0}} \, \mathrm{d}V - \int_{\Omega} {(\bm{N}_{i}^u)}^{\mathsf{T}} \mathbf{b} \, \mathrm{d}V - \int_{\partial \Omega_{h}} {(\bm{N}_{i}^u)}^{\mathsf{T}} \mathbf{h} \, \mathrm{d}S\\[3mm]
    r_{i}^{\phi}=& \int_{\Omega} \left\{ g^{\prime}(\phi) N_{i} \, \mathcal{H} +f(\bar{\alpha})\frac{G_c}{4 c_{w}}\left(\frac{w^{\prime}(\phi)}{\ell} N_{i}+ 2\ell {(\mathbf{B}_{i})}^{\mathsf{T}} \nabla \phi \right) \right\} \, \mathrm{d}V - \int_{\partial \Omega_{\mathfrak{f}}} N_{i} \, \mathfrak{f}\, \mathrm{d}S
\end{split}
\label{eq:{RHS}}
\end{equation}

To calculate the consistent tangent stiffness matrices, the residuals can be differentiated with respect to the nodal variables, resulting in the following expression:
\begin{equation}
\begin{split}
    \bm{K}_{ij}^{u} &= \dfrac{\partial \mathbf{r}_{i}^u}{\partial \mathbf{u}_{j}} = \int_{\Omega} \big[g(\phi)+k\big] {(\bm{B}_{i}^{u})}^{\mathsf{T}} \bm{\mathcal{L}}_{0}  \, \bm{B}_{j}^{u} \, \mathrm{d}V \\[3mm]
    \bm{K}_{ij}^{\phi} &=  \dfrac{\partial r_{i}^{\phi}}{\partial \phi_{j}} = \int_{\Omega} \left\{ \left( g^{\prime\prime}(\phi)\,\mathcal{H} + f(\bar{\alpha})\dfrac{G_c}{4c_w\ell}w^{\prime\prime}(\phi) \right) N_{i} N_{j} + f(\bar{\alpha})\dfrac{G_c\ell}{2c_w} {(\mathbf{B}_{i})}^{\mathsf{T}} \mathbf{B}_{j} \right\} \, \mathrm{d}V
\end{split}
\label{eq:[K]}
\end{equation}

We then employ an efficient quasi-Newton monolithic solution strategy \citep{Wu2020d, Kristensen2020b}\textcolor{black}{, which is robust despite the non-convexity of the phase field functional and avoids the time-step dependency of staggered schemes,} to solve the resulting finite element system of equations
\begin{equation}
    \begin{bmatrix}
    {\bm{K}^{u}} & {0} \\[0.3em] 
    {0} & {\bm{K}^{\phi}}
    \end{bmatrix}
    \begin{Bmatrix}
    {\mathbf{u}}\\[0.3em] 
    {\bm{\phi}}
    \end{Bmatrix}
    =\begin{Bmatrix}
    {\mathbf{r}^{u}}\\[0.3em]
    {\mathbf{r}^{\phi}}
    \end{Bmatrix}
    \label{eq:FEsystemEqs}
\end{equation}

\textcolor{black}{The solution sequence within an increment $[t, t+\Delta t]$ is summarised in Algorithm~\ref{alg:solution}.}

\begin{algorithm}[H]
\color{black}
\caption{Solution sequence within an increment $[t, t+\Delta t]$.}
\label{alg:solution}
\Repeat{convergence}{
Compute $\psi_0^+$ and $\alpha$ from the current iteration $(\mathbf{u}, \phi)$, and update $\alpha_\mathrm{max}$\;
Update $\bar{\alpha}$ via Eqs.~(\ref{eq:alphB})--(\ref{eq:dalphB_3}), then $f(\bar{\alpha})$ and $\mathcal{H}$\;
Assemble Eqs.~(\ref{eq:{RHS}})--(\ref{eq:[K]}) and update $(\mathbf{u}, \phi)$ via BFGS\;
}
Store the converged state variables and proceed to the next increment\;
\end{algorithm}

\end{appendix}



\small
\begin{thebibliography}{86}
\expandafter\ifx\csname natexlab\endcsname\relax\def\natexlab#1{#1}\fi
\providecommand{\url}[1]{\texttt{#1}}
\providecommand{\href}[2]{#2}
\providecommand{\path}[1]{#1}
\providecommand{\DOIprefix}{doi:}
\providecommand{\ArXivprefix}{arXiv:}
\providecommand{\URLprefix}{URL: }
\providecommand{\Pubmedprefix}{pmid:}
\providecommand{\doi}[1]{\href{http://dx.doi.org/#1}{\path{#1}}}
\providecommand{\Pubmed}[1]{\href{pmid:#1}{\path{#1}}}
\providecommand{\bibinfo}[2]{#2}
\ifx\xfnm\relax \def\xfnm[#1]{\unskip,\space#1}\fi
\bibitem[{Ai et~al.(2022)Ai, Wu and Mart{\'\i}nez-Pa{\~n}eda}]{ai2022coupled}
\bibinfo{author}{Ai, W.}, \bibinfo{author}{Wu, B.},
  \bibinfo{author}{Mart{\'\i}nez-Pa{\~n}eda, E.}, \bibinfo{year}{2022}.
\newblock \bibinfo{title}{A coupled phase field formulation for modelling
  fatigue cracking in lithium-ion battery electrode particles}.
\newblock \bibinfo{journal}{Journal of Power Sources} \bibinfo{volume}{544},
  \bibinfo{pages}{231805}.
\bibitem[{Alessi and Ulloa(2023)}]{alessi2023endowing}
\bibinfo{author}{Alessi, R.}, \bibinfo{author}{Ulloa, J.},
  \bibinfo{year}{2023}.
\newblock \bibinfo{title}{Endowing griffith’s fracture theory with the
  ability to describe fatigue cracks}.
\newblock \bibinfo{journal}{Engineering Fracture Mechanics}
  \bibinfo{volume}{281}, \bibinfo{pages}{109048}.
\bibitem[{Alessi et~al.(2018)Alessi, Vidoli and Lorenzis}]{Alessi2018b}
\bibinfo{author}{Alessi, R.}, \bibinfo{author}{Vidoli, S.},
  \bibinfo{author}{Lorenzis, L.D.}, \bibinfo{year}{2018}.
\newblock \bibinfo{title}{A phenomenological approach to fatigue with a
  variational phase-field model: The one-dimensional case}.
\newblock \bibinfo{journal}{Engineering Fracture Mechanics}
  \bibinfo{volume}{190}, \bibinfo{pages}{53--73}.
\bibitem[{Allegri(2020)}]{Allegri2020}
\bibinfo{author}{Allegri, G.}, \bibinfo{year}{2020}.
\newblock \bibinfo{title}{A unified formulation for fatigue crack onset and
  growth via cohesive zone modelling}.
\newblock \bibinfo{journal}{Journal of the Mechanics and Physics of Solids}
  \bibinfo{volume}{138}, \bibinfo{pages}{103900}.
\bibitem[{Allegri and Wisnom(2012)}]{Allegri2012}
\bibinfo{author}{Allegri, G.}, \bibinfo{author}{Wisnom, M.R.},
  \bibinfo{year}{2012}.
\newblock \bibinfo{title}{A non-linear damage evolution model for mode {II}
  fatigue delamination onset and growth}.
\newblock \bibinfo{journal}{International Journal of Fatigue}
  \bibinfo{volume}{43}, \bibinfo{pages}{226--234}.
\bibitem[{Ambati et~al.(2015)Ambati, Gerasimov and Lorenzis}]{Ambati2015a}
\bibinfo{author}{Ambati, M.}, \bibinfo{author}{Gerasimov, T.},
  \bibinfo{author}{Lorenzis, L.D.}, \bibinfo{year}{2015}.
\newblock \bibinfo{title}{A review on phase-field models of brittle fracture
  and a new fast hybrid formulation}.
\newblock \bibinfo{journal}{Computational Mechanics} \bibinfo{volume}{55},
  \bibinfo{pages}{383--405}.
\bibitem[{Amor et~al.(2009)Amor, Marigo and Maurini}]{Amor2009}
\bibinfo{author}{Amor, H.}, \bibinfo{author}{Marigo, J.J.},
  \bibinfo{author}{Maurini, C.}, \bibinfo{year}{2009}.
\newblock \bibinfo{title}{Regularized formulation of the variational brittle
  fracture with unilateral contact: Numerical experiments}.
\newblock \bibinfo{journal}{Journal of the Mechanics and Physics of Solids}
  \bibinfo{volume}{57}, \bibinfo{pages}{1209--1229}.
\bibitem[{Andersons et~al.(2001)Andersons, Hojo and Ochiai}]{Andersons2001}
\bibinfo{author}{Andersons, J.}, \bibinfo{author}{Hojo, M.},
  \bibinfo{author}{Ochiai, S.}, \bibinfo{year}{2001}.
\newblock \bibinfo{title}{Model of delamination propagation in brittle-matrix
  composites under cyclic loading}.
\newblock \bibinfo{journal}{Journal of reinforced plastics and composites}
  \bibinfo{volume}{20}, \bibinfo{pages}{431--450}.
\bibitem[{{ASTM International}(2008)}]{ASTM2008}
\bibinfo{author}{{ASTM International}}, \bibinfo{year}{2008}.
\newblock \bibinfo{title}{Standard test method for measurement of fatigue crack
  growth rates}.
\newblock \bibinfo{note}{{ASTM E647-08}}.
\bibitem[{Baktheer et~al.(2024)Baktheer, Mart{\'\i}nez-Pa{\~n}eda and
  Aldakheel}]{baktheer2024phase}
\bibinfo{author}{Baktheer, A.}, \bibinfo{author}{Mart{\'\i}nez-Pa{\~n}eda, E.},
  \bibinfo{author}{Aldakheel, F.}, \bibinfo{year}{2024}.
\newblock \bibinfo{title}{Phase field cohesive zone modeling for fatigue crack
  propagation in quasi-brittle materials}.
\newblock \bibinfo{journal}{Computer Methods in Applied Mechanics and
  Engineering} \bibinfo{volume}{422}, \bibinfo{pages}{116834}.
\bibitem[{Bhattacharya and Ellingwood(1998)}]{bhattacharya1998continuum}
\bibinfo{author}{Bhattacharya, B.}, \bibinfo{author}{Ellingwood, B.},
  \bibinfo{year}{1998}.
\newblock \bibinfo{title}{Continuum damage mechanics analysis of fatigue crack
  initiation}.
\newblock \bibinfo{journal}{International journal of fatigue}
  \bibinfo{volume}{20}, \bibinfo{pages}{631--639}.
\bibitem[{Bourdin et~al.(2000)Bourdin, Francfort and
  Marigo}]{bourdin2000numerical}
\bibinfo{author}{Bourdin, B.}, \bibinfo{author}{Francfort, G.A.},
  \bibinfo{author}{Marigo, J.J.}, \bibinfo{year}{2000}.
\newblock \bibinfo{title}{Numerical experiments in revisited brittle fracture}.
\newblock \bibinfo{journal}{Journal of the Mechanics and Physics of Solids}
  \bibinfo{volume}{48}, \bibinfo{pages}{797--826}.
\bibitem[{Carrara et~al.(2020)Carrara, Ambati, Alessi and
  Lorenzis}]{Carrara2020}
\bibinfo{author}{Carrara, P.}, \bibinfo{author}{Ambati, M.},
  \bibinfo{author}{Alessi, R.}, \bibinfo{author}{Lorenzis, L.D.},
  \bibinfo{year}{2020}.
\newblock \bibinfo{title}{A framework to model the fatigue behavior of brittle
  materials based on a variational phase-field approach}.
\newblock \bibinfo{journal}{Computer Methods in Applied Mechanics and
  Engineering} \bibinfo{volume}{361}, \bibinfo{pages}{112731}.
\bibitem[{Castill{\'o}n et~al.(2025)Castill{\'o}n, Romero and
  Segurado}]{castillon2025phase}
\bibinfo{author}{Castill{\'o}n, M.}, \bibinfo{author}{Romero, I.},
  \bibinfo{author}{Segurado, J.}, \bibinfo{year}{2025}.
\newblock \bibinfo{title}{A phase-field approach to fatigue analysis: Bridging
  theory and simulation}.
\newblock \bibinfo{journal}{International Journal of Fatigue} ,
  \bibinfo{pages}{109397}.
\bibitem[{Chudnovsky et~al.(1987)Chudnovsky, Chaoui and Moet}]{Chudnovsky1987}
\bibinfo{author}{Chudnovsky, A.}, \bibinfo{author}{Chaoui, K.},
  \bibinfo{author}{Moet, A.}, \bibinfo{year}{1987}.
\newblock \bibinfo{title}{Curvilinear crack layer propagation}.
\newblock \bibinfo{journal}{Journal of materials science letters}
  \bibinfo{volume}{6}, \bibinfo{pages}{1033--1038}.
\bibitem[{Chudnovsky et~al.(1990)Chudnovsky, Huang and Kunin}]{Chudnovsky1990}
\bibinfo{author}{Chudnovsky, A.}, \bibinfo{author}{Huang, W.L.},
  \bibinfo{author}{Kunin, B.}, \bibinfo{year}{1990}.
\newblock \bibinfo{title}{Effect of damage on fatigue crack propagation in
  polystyrene}.
\newblock \bibinfo{journal}{Polymer Engineering \& Science}
  \bibinfo{volume}{30}, \bibinfo{pages}{1303--1308}.
\bibitem[{Ciavarella and Monno(2006)}]{Ciavarella2006}
\bibinfo{author}{Ciavarella, M.}, \bibinfo{author}{Monno, F.},
  \bibinfo{year}{2006}.
\newblock \bibinfo{title}{On the possible generalizations of the
  kitagawa--takahashi diagram and of the el haddad equation to finite life}.
\newblock \bibinfo{journal}{International Journal of Fatigue}
  \bibinfo{volume}{28}, \bibinfo{pages}{1826--1837}.
\bibitem[{Cui et~al.(2024)Cui, Bortot, Ortolani and
  Mart{\'\i}nez-Pa{\~n}eda}]{cui2024computational}
\bibinfo{author}{Cui, C.}, \bibinfo{author}{Bortot, P.},
  \bibinfo{author}{Ortolani, M.}, \bibinfo{author}{Mart{\'\i}nez-Pa{\~n}eda,
  E.}, \bibinfo{year}{2024}.
\newblock \bibinfo{title}{Computational predictions of hydrogen-assisted
  fatigue crack growth}.
\newblock \bibinfo{journal}{International Journal of Hydrogen Energy}
  \bibinfo{volume}{72}, \bibinfo{pages}{315--325}.
\bibitem[{D{\'a}vila(2018)}]{Davila2018}
\bibinfo{author}{D{\'a}vila, C.G.}, \bibinfo{year}{2018}.
\newblock \bibinfo{title}{From {S-N} to the {Paris} law with a new mixed-mode
  cohesive fatigue model}.
\newblock \bibinfo{type}{Technical Report}
  \bibinfo{number}{NASA/TP-2018-219838}. NASA Langley Research Center.
\bibitem[{D{\'a}vila(2020)}]{davila2020sn}
\bibinfo{author}{D{\'a}vila, C.G.}, \bibinfo{year}{2020}.
\newblock \bibinfo{title}{From sn to the paris law with a new mixed-mode
  cohesive fatigue model for delamination in composites}.
\newblock \bibinfo{journal}{Theoretical and Applied Fracture Mechanics}
  \bibinfo{volume}{106}, \bibinfo{pages}{102499}.
\bibitem[{Dong et~al.(2024)Dong, Yu, Zhang, Natarajan
  et~al.}]{dong2024framework}
\bibinfo{author}{Dong, X.}, \bibinfo{author}{Yu, T.}, \bibinfo{author}{Zhang,
  Q.}, \bibinfo{author}{Natarajan, S.}, et~al., \bibinfo{year}{2024}.
\newblock \bibinfo{title}{A framework to model freeze/thaw-induced crack
  propagation in concrete based on a fatigue phase-field method}.
\newblock \bibinfo{journal}{Engineering Fracture Mechanics}
  \bibinfo{volume}{306}, \bibinfo{pages}{110260}.
\bibitem[{Fleck et~al.(1994)Fleck, Kang and Ashby}]{Fleck1994}
\bibinfo{author}{Fleck, N.A.}, \bibinfo{author}{Kang, K.J.},
  \bibinfo{author}{Ashby, M.F.}, \bibinfo{year}{1994}.
\newblock \bibinfo{title}{Overview no. 112: The cyclic properties of
  engineering materials}.
\newblock \bibinfo{journal}{Acta Metallurgica et Materialia}
  \bibinfo{volume}{42}, \bibinfo{pages}{365--381}.
\bibitem[{Freddi and Royer-Carfagni(2010)}]{Freddi2010}
\bibinfo{author}{Freddi, F.}, \bibinfo{author}{Royer-Carfagni, G.},
  \bibinfo{year}{2010}.
\newblock \bibinfo{title}{Regularized variational theories of fracture: A
  unified approach}.
\newblock \bibinfo{journal}{Journal of the Mechanics and Physics of Solids}
  \bibinfo{volume}{58}, \bibinfo{pages}{1154--1174}.
\bibitem[{Ge et~al.(2024)Ge, Zhou, Ying, Bagherifard and
  Guagliano}]{ge2024combining}
\bibinfo{author}{Ge, X.}, \bibinfo{author}{Zhou, L.}, \bibinfo{author}{Ying,
  Y.}, \bibinfo{author}{Bagherifard, S.}, \bibinfo{author}{Guagliano, M.},
  \bibinfo{year}{2024}.
\newblock \bibinfo{title}{Combining phase field method and critical distance
  theory for predicting fatigue life of notched specimens}.
\newblock \bibinfo{journal}{International Journal of Mechanical Sciences}
  \bibinfo{volume}{282}, \bibinfo{pages}{109608}.
\bibitem[{Golahmar et~al.(2022)Golahmar, Kristensen, Niordson and
  Mart{\'\i}nez-Pa{\~n}eda}]{Golahmar2022}
\bibinfo{author}{Golahmar, A.}, \bibinfo{author}{Kristensen, P.K.},
  \bibinfo{author}{Niordson, C.F.}, \bibinfo{author}{Mart{\'\i}nez-Pa{\~n}eda,
  E.}, \bibinfo{year}{2022}.
\newblock \bibinfo{title}{A phase field model for hydrogen-assisted fatigue}.
\newblock \bibinfo{journal}{International Journal of Fatigue}
  \bibinfo{volume}{154}, \bibinfo{pages}{106521}.
\bibitem[{Golahmar et~al.(2023)Golahmar, Niordson and
  Mart{\'\i}nez-Pa{\~n}eda}]{Golahmar2023}
\bibinfo{author}{Golahmar, A.}, \bibinfo{author}{Niordson, C.F.},
  \bibinfo{author}{Mart{\'\i}nez-Pa{\~n}eda, E.}, \bibinfo{year}{2023}.
\newblock \bibinfo{title}{A phase field model for high-cycle fatigue:
  Total-life analysis}.
\newblock \bibinfo{journal}{International Journal of Fatigue}
  \bibinfo{volume}{170}, \bibinfo{pages}{107558}.
\bibitem[{H{\"a}rtelt et~al.(2013)H{\"a}rtelt, F{\"u}nfschilling, Schwind,
  Riesch-Oppermann, Fett and Kruzic}]{Hartelt2013}
\bibinfo{author}{H{\"a}rtelt, M.}, \bibinfo{author}{F{\"u}nfschilling, S.},
  \bibinfo{author}{Schwind, T.}, \bibinfo{author}{Riesch-Oppermann, H.},
  \bibinfo{author}{Fett, T.}, \bibinfo{author}{Kruzic, J.J.},
  \bibinfo{year}{2013}.
\newblock \bibinfo{title}{Deducing the fatigue crack growth rates of natural
  flaws in silicon nitride ceramics: Role of {R}-curves}.
\newblock \bibinfo{journal}{Journal of the American Ceramic Society}
  \bibinfo{volume}{96}, \bibinfo{pages}{2593--2597}.
\bibitem[{Hasan and Baxevanis(2021)}]{hasan2021phase}
\bibinfo{author}{Hasan, M.M.}, \bibinfo{author}{Baxevanis, T.},
  \bibinfo{year}{2021}.
\newblock \bibinfo{title}{A phase-field model for low-cycle fatigue of brittle
  materials}.
\newblock \bibinfo{journal}{International Journal of Fatigue}
  \bibinfo{volume}{150}, \bibinfo{pages}{106297}.
\bibitem[{Heinzmann et~al.(2024)Heinzmann, Carrara, Ambati, Mirzaei and
  De~Lorenzis}]{heinzmann2024adaptive}
\bibinfo{author}{Heinzmann, J.}, \bibinfo{author}{Carrara, P.},
  \bibinfo{author}{Ambati, M.}, \bibinfo{author}{Mirzaei, A.M.},
  \bibinfo{author}{De~Lorenzis, L.}, \bibinfo{year}{2024}.
\newblock \bibinfo{title}{An adaptive acceleration scheme for phase-field
  fatigue computations}.
\newblock \bibinfo{journal}{Computational Mechanics} , \bibinfo{pages}{1--32}.
\bibitem[{Hillerborg et~al.(1976)Hillerborg, Mod{\'e}er and
  Petersson}]{hillerborg1976analysis}
\bibinfo{author}{Hillerborg, A.}, \bibinfo{author}{Mod{\'e}er, M.},
  \bibinfo{author}{Petersson, P.E.}, \bibinfo{year}{1976}.
\newblock \bibinfo{title}{Analysis of crack formation and crack growth in
  concrete by means of fracture mechanics and finite elements}.
\newblock \bibinfo{journal}{Cement and concrete research} \bibinfo{volume}{6},
  \bibinfo{pages}{773--781}.
\bibitem[{Jaccon et~al.(2023)Jaccon, Prabel, Moln{\'a}r, Bluth{\'e} and
  Gravouil}]{jaccon2023adaptive}
\bibinfo{author}{Jaccon, A.}, \bibinfo{author}{Prabel, B.},
  \bibinfo{author}{Moln{\'a}r, G.}, \bibinfo{author}{Bluth{\'e}, J.},
  \bibinfo{author}{Gravouil, A.}, \bibinfo{year}{2023}.
\newblock \bibinfo{title}{Adaptive mesh refinement and cycle jumps for
  phase-field fatigue fracture modeling}.
\newblock \bibinfo{journal}{Finite Elements in Analysis and Design}
  \bibinfo{volume}{224}, \bibinfo{pages}{104004}.
\bibitem[{Juki{\'c} et~al.(2023)Juki{\'c}, Ambati, Jarak, K{\"a}stner and
  Tonkovi{\'c}}]{jukic2023calibration}
\bibinfo{author}{Juki{\'c}, K.}, \bibinfo{author}{Ambati, M.},
  \bibinfo{author}{Jarak, T.}, \bibinfo{author}{K{\"a}stner, M.},
  \bibinfo{author}{Tonkovi{\'c}, Z.}, \bibinfo{year}{2023}.
\newblock \bibinfo{title}{Calibration of phase-field brittle fatigue model by
  purposeful design of crack driving forces}.
\newblock \bibinfo{journal}{Engineering fracture mechanics}
  \bibinfo{volume}{289}, \bibinfo{pages}{109341}.
\bibitem[{Khalil et~al.(2022)Khalil, Elghazouli and
  Martínez-Pañeda}]{Khalil2022}
\bibinfo{author}{Khalil, Z.}, \bibinfo{author}{Elghazouli, A.Y.},
  \bibinfo{author}{Martínez-Pañeda, E.}, \bibinfo{year}{2022}.
\newblock \bibinfo{title}{A generalised phase field model for fatigue crack
  growth in elastic–plastic solids with an efficient monolithic solver}.
\newblock \bibinfo{journal}{Computer Methods in Applied Mechanics and
  Engineering} \bibinfo{volume}{388}, \bibinfo{pages}{114286}.
\bibitem[{Kitagawa(1976)}]{kitagawa1976applicability}
\bibinfo{author}{Kitagawa, H.}, \bibinfo{year}{1976}.
\newblock \bibinfo{title}{Applicability of fracture mechanics to very small
  cracks or the cracks in the early stage}, in: \bibinfo{booktitle}{Proc. 2nd
  int. conf. on mechanical behaviour of materials}, pp.
  \bibinfo{pages}{627--631}.
\bibitem[{Kristensen et~al.(2023)Kristensen, Golahmar, Mart{\'\i}nez-Pa{\~n}eda
  and Niordson}]{Kristensen2023}
\bibinfo{author}{Kristensen, P.K.}, \bibinfo{author}{Golahmar, A.},
  \bibinfo{author}{Mart{\'\i}nez-Pa{\~n}eda, E.}, \bibinfo{author}{Niordson,
  C.F.}, \bibinfo{year}{2023}.
\newblock \bibinfo{title}{Accelerated high-cycle phase field fatigue
  predictions}.
\newblock \bibinfo{journal}{European Journal of Mechanics / A Solids}
  \bibinfo{volume}{100}, \bibinfo{pages}{104991}.
\bibitem[{Kristensen and Martínez-Pañeda(2020)}]{Kristensen2020b}
\bibinfo{author}{Kristensen, P.K.}, \bibinfo{author}{Martínez-Pañeda, E.},
  \bibinfo{year}{2020}.
\newblock \bibinfo{title}{Phase field fracture modelling using quasi-newton
  methods and a new adaptive step scheme}.
\newblock \bibinfo{journal}{Theoretical and Applied Fracture Mechanics}
  \bibinfo{volume}{107}, \bibinfo{pages}{102446}.
\bibitem[{Kristensen et~al.(2021)Kristensen, Niordson and
  Martínez-Pañeda}]{Kristensen2021}
\bibinfo{author}{Kristensen, P.K.}, \bibinfo{author}{Niordson, C.F.},
  \bibinfo{author}{Martínez-Pañeda, E.}, \bibinfo{year}{2021}.
\newblock \bibinfo{title}{An assessment of phase field fracture: crack
  initiation and growth}.
\newblock \bibinfo{journal}{Philosophical Transactions of the Royal Society A:
  Mathematical, Physical and Engineering Sciences} \bibinfo{volume}{379},
  \bibinfo{pages}{20210021}.
\bibitem[{Kun et~al.(2008)Kun, Carmona, Andrade~Jr. and Herrmann}]{Kun2008}
\bibinfo{author}{Kun, F.}, \bibinfo{author}{Carmona, H.A.},
  \bibinfo{author}{Andrade~Jr., J.S.}, \bibinfo{author}{Herrmann, H.J.},
  \bibinfo{year}{2008}.
\newblock \bibinfo{title}{Universality behind basquin’s law of fatigue}.
\newblock \bibinfo{journal}{Physical review letters} \bibinfo{volume}{100},
  \bibinfo{pages}{094301}.
\bibitem[{Li et~al.(2023)Li, Li, Li, Yang, Shen, Wang and Zhou}]{li2023review}
\bibinfo{author}{Li, P.}, \bibinfo{author}{Li, W.}, \bibinfo{author}{Li, B.},
  \bibinfo{author}{Yang, S.}, \bibinfo{author}{Shen, Y.},
  \bibinfo{author}{Wang, Q.}, \bibinfo{author}{Zhou, K.}, \bibinfo{year}{2023}.
\newblock \bibinfo{title}{A review on phase field models for fracture and
  fatigue}.
\newblock \bibinfo{journal}{Engineering Fracture Mechanics}
  \bibinfo{volume}{289}, \bibinfo{pages}{109419}.
\bibitem[{Li and Chudnovsky(1996)}]{Li1996}
\bibinfo{author}{Li, R.S.}, \bibinfo{author}{Chudnovsky, A.},
  \bibinfo{year}{1996}.
\newblock \bibinfo{title}{Examination of the fatigue crack growth equations}.
\newblock \bibinfo{journal}{International journal of fracture}
  \bibinfo{volume}{81}, \bibinfo{pages}{343--355}.
\bibitem[{Li et~al.(2024)Li, Zhou, Xing, He, Yu and Wang}]{li2024phase}
\bibinfo{author}{Li, X.}, \bibinfo{author}{Zhou, C.}, \bibinfo{author}{Xing,
  C.}, \bibinfo{author}{He, A.}, \bibinfo{author}{Yu, J.},
  \bibinfo{author}{Wang, G.}, \bibinfo{year}{2024}.
\newblock \bibinfo{title}{A phase-field fracture model for fatigue behavior in
  fiber-reinforced composites}.
\newblock \bibinfo{journal}{International Journal of Mechanical Sciences}
  \bibinfo{volume}{269}, \bibinfo{pages}{108989}.
\bibitem[{Liu and Chen(1991a)}]{Liu1991a}
\bibinfo{author}{Liu, S.Y.}, \bibinfo{author}{Chen, I.W.},
  \bibinfo{year}{1991}a.
\newblock \bibinfo{title}{Fatigue of yttria-stabilized zirconia: {I}, fatigue
  damage, fracture origins, and lifetime prediction}.
\newblock \bibinfo{journal}{Journal of the American Ceramic Society}
  \bibinfo{volume}{74}, \bibinfo{pages}{1197--1205}.
\bibitem[{Liu and Chen(1991b)}]{Liu1991b}
\bibinfo{author}{Liu, S.Y.}, \bibinfo{author}{Chen, I.W.},
  \bibinfo{year}{1991}b.
\newblock \bibinfo{title}{Fatigue of yttria-stabilized zirconia: {II}, crack
  propagation, fatigue striations, and short-crack behavior}.
\newblock \bibinfo{journal}{Journal of the American Ceramic Society}
  \bibinfo{volume}{74}, \bibinfo{pages}{1206--1216}.
\bibitem[{Lo et~al.(2019)Lo, Borden, Ravi-Chandar and Landis}]{Lo2019}
\bibinfo{author}{Lo, Y.S.}, \bibinfo{author}{Borden, M.J.},
  \bibinfo{author}{Ravi-Chandar, K.}, \bibinfo{author}{Landis, C.M.},
  \bibinfo{year}{2019}.
\newblock \bibinfo{title}{A phase-field model for fatigue crack growth}.
\newblock \bibinfo{journal}{Journal of the Mechanics and Physics of Solids}
  \bibinfo{volume}{132}, \bibinfo{pages}{103684}.
\bibitem[{Lucarini et~al.(2023)Lucarini, Dunne and
  Mart{\'\i}nez-Pa{\~n}eda}]{lucarini2023fft}
\bibinfo{author}{Lucarini, S.}, \bibinfo{author}{Dunne, F.P.},
  \bibinfo{author}{Mart{\'\i}nez-Pa{\~n}eda, E.}, \bibinfo{year}{2023}.
\newblock \bibinfo{title}{An fft-based crystal plasticity phase-field model for
  micromechanical fatigue cracking based on the stored energy density}.
\newblock \bibinfo{journal}{International Journal of Fatigue}
  \bibinfo{volume}{172}, \bibinfo{pages}{107670}.
\bibitem[{Martínez-Pañeda et~al.(2018)Martínez-Pañeda, Golahmar and
  Niordson}]{Martinez-Paneda2018}
\bibinfo{author}{Martínez-Pañeda, E.}, \bibinfo{author}{Golahmar, A.},
  \bibinfo{author}{Niordson, C.F.}, \bibinfo{year}{2018}.
\newblock \bibinfo{title}{A phase field formulation for hydrogen assisted
  cracking}.
\newblock \bibinfo{journal}{Computer Methods in Applied Mechanics and
  Engineering} \bibinfo{volume}{342}, \bibinfo{pages}{742--761}.
\bibitem[{Mettu et~al.(1999)Mettu, Shivakumar, Beek, Yeh, Williams, Forman,
  McMahon and Newman}]{Mettu1999}
\bibinfo{author}{Mettu, S.R.}, \bibinfo{author}{Shivakumar, V.},
  \bibinfo{author}{Beek, J.M.}, \bibinfo{author}{Yeh, F.},
  \bibinfo{author}{Williams, L.C.}, \bibinfo{author}{Forman, R.G.},
  \bibinfo{author}{McMahon, J.J.}, \bibinfo{author}{Newman, J.C.},
  \bibinfo{year}{1999}.
\newblock \bibinfo{title}{Nasgro 3.0 - a: software for analyzing aging
  aircraft}.
\newblock \bibinfo{journal}{Nasa Conference Publication} ,
  \bibinfo{pages}{792--801}.
\bibitem[{Miehe et~al.(2010a)Miehe, Hofacker and Welschinger}]{Miehe2010b}
\bibinfo{author}{Miehe, C.}, \bibinfo{author}{Hofacker, M.},
  \bibinfo{author}{Welschinger, F.}, \bibinfo{year}{2010}a.
\newblock \bibinfo{title}{A phase field model for rate-independent crack
  propagation: Robust algorithmic implementation based on operator splits}.
\newblock \bibinfo{journal}{Computer Methods in Applied Mechanics and
  Engineering} \bibinfo{volume}{199}, \bibinfo{pages}{2765--2778}.
\bibitem[{Miehe et~al.(2010b)Miehe, Welshinger and Hofacker}]{Miehe2010a}
\bibinfo{author}{Miehe, C.}, \bibinfo{author}{Welshinger, F.},
  \bibinfo{author}{Hofacker, M.}, \bibinfo{year}{2010}b.
\newblock \bibinfo{title}{Thermodynamically consistent phase-field models of
  fracture: Variational principles and multi-field fe implementations}.
\newblock \bibinfo{journal}{International Journal for Numerical Methods in
  Engineering} \bibinfo{volume}{83}, \bibinfo{pages}{1273--1311}.
\bibitem[{MIL-HDBK-5H(1998)}]{MIL1998}
\bibinfo{author}{MIL-HDBK-5H}, \bibinfo{year}{1998}.
\newblock \bibinfo{title}{Military Handbook: Metallic Materials and Elements
  for Aerospace Vehicle Structures}.
\newblock \bibinfo{publisher}{U.S. Department of Defense}.
\bibitem[{Nguyen et~al.(1997)Nguyen, Maloney and Dauskardt}]{Nguyen1997}
\bibinfo{author}{Nguyen, N.C.}, \bibinfo{author}{Maloney, W.J.},
  \bibinfo{author}{Dauskardt, R.H.}, \bibinfo{year}{1997}.
\newblock \bibinfo{title}{Reliability of pmma bone cement fixation: fracture
  and fatigue crack-growth behaviour}.
\newblock \bibinfo{journal}{Journal of Materials Science: Materials in
  Medicine} \bibinfo{volume}{8}, \bibinfo{pages}{473--483}.
\bibitem[{Noii et~al.(2024)Noii, Milijasevic, Waisman and
  Khodadadian}]{noii2024fatigue}
\bibinfo{author}{Noii, N.}, \bibinfo{author}{Milijasevic, D.},
  \bibinfo{author}{Waisman, H.}, \bibinfo{author}{Khodadadian, A.},
  \bibinfo{year}{2024}.
\newblock \bibinfo{title}{Fatigue failure theory for lithium diffusion induced
  fracture in lithium-ion battery electrode particles}.
\newblock \bibinfo{journal}{Computer Methods in Applied Mechanics and
  Engineering} \bibinfo{volume}{428}, \bibinfo{pages}{117068}.
\bibitem[{Oller et~al.(2005)Oller, Salom{\'o}n and
  O{\~n}ate}]{oller2005continuum}
\bibinfo{author}{Oller, S.}, \bibinfo{author}{Salom{\'o}n, O.},
  \bibinfo{author}{O{\~n}ate, E.}, \bibinfo{year}{2005}.
\newblock \bibinfo{title}{A continuum mechanics model for mechanical fatigue
  analysis}.
\newblock \bibinfo{journal}{Computational Materials Science}
  \bibinfo{volume}{32}, \bibinfo{pages}{175--195}.
\bibitem[{Paris and Erdogan(1963)}]{Paris1963}
\bibinfo{author}{Paris, P.}, \bibinfo{author}{Erdogan, F.},
  \bibinfo{year}{1963}.
\newblock \bibinfo{title}{A critical analysis of crack propagation laws}.
\newblock \bibinfo{journal}{Journal of Basic Engineering} \bibinfo{volume}{85},
  \bibinfo{pages}{528--533}.
\bibitem[{Pham et~al.(2011)Pham, Amor, Marigo and Maurini}]{Pham2011}
\bibinfo{author}{Pham, K.}, \bibinfo{author}{Amor, H.},
  \bibinfo{author}{Marigo, J.J.}, \bibinfo{author}{Maurini, C.},
  \bibinfo{year}{2011}.
\newblock \bibinfo{title}{Gradient damage models and their use to approximate
  brittle fracture}.
\newblock \bibinfo{journal}{International Journal of Damage Mechanics}
  \bibinfo{volume}{20}, \bibinfo{pages}{618--652}.
\bibitem[{Pugno et~al.(2006)Pugno, Ciavarella, Cornetti and
  Carpinteri}]{Pugno2006}
\bibinfo{author}{Pugno, N.}, \bibinfo{author}{Ciavarella, M.},
  \bibinfo{author}{Cornetti, P.}, \bibinfo{author}{Carpinteri, A.},
  \bibinfo{year}{2006}.
\newblock \bibinfo{title}{A generalized paris’ law for fatigue crack growth}.
\newblock \bibinfo{journal}{Journal of the Mechanics and Physics of Solids}
  \bibinfo{volume}{54}, \bibinfo{pages}{1333--1349}.
\bibitem[{Roe and Siegmund(2003)}]{roe2003irreversible}
\bibinfo{author}{Roe, K.}, \bibinfo{author}{Siegmund, T.},
  \bibinfo{year}{2003}.
\newblock \bibinfo{title}{An irreversible cohesive zone model for interface
  fatigue crack growth simulation}.
\newblock \bibinfo{journal}{Engineering fracture mechanics}
  \bibinfo{volume}{70}, \bibinfo{pages}{209--232}.
\bibitem[{Rubinstein(1991)}]{Rubinstein1991}
\bibinfo{author}{Rubinstein, A.A.}, \bibinfo{year}{1991}.
\newblock \bibinfo{title}{Mechanics of the crack path formation}.
\newblock \bibinfo{journal}{International Journal of Fracture}
  \bibinfo{volume}{47}, \bibinfo{pages}{291--305}.
\bibitem[{Saha et~al.(2024)Saha, Dolbow and Lopez-Pamies}]{saha2024griffith}
\bibinfo{author}{Saha, S.}, \bibinfo{author}{Dolbow, J.E.},
  \bibinfo{author}{Lopez-Pamies, O.}, \bibinfo{year}{2024}.
\newblock \bibinfo{title}{A griffith description of fracture for non-monotonic
  loading with application to fatigue}.
\newblock \bibinfo{journal}{Journal of the Mechanics and Physics of Solids}
  \bibinfo{volume}{191}, \bibinfo{pages}{105754}.
\bibitem[{Sakaguchi et~al.(2020)Sakaguchi, Shiraiwa, Chivavibul and
  Enoki}]{Sakaguchi2020}
\bibinfo{author}{Sakaguchi, R.}, \bibinfo{author}{Shiraiwa, T.},
  \bibinfo{author}{Chivavibul, P.}, \bibinfo{author}{Enoki, M.},
  \bibinfo{year}{2020}.
\newblock \bibinfo{title}{Prediction of fatigue life of steels in consideration
  of defect-induced crack initiation and propagation}.
\newblock \bibinfo{journal}{ISIJ International} \bibinfo{volume}{60},
  \bibinfo{pages}{799--806}.
\bibitem[{Sarem et~al.(2025)Sarem, Deresse, Verstrynge and
  Fran{\c{c}}ois}]{sarem2025micromechanics}
\bibinfo{author}{Sarem, M.}, \bibinfo{author}{Deresse, N.E.},
  \bibinfo{author}{Verstrynge, E.}, \bibinfo{author}{Fran{\c{c}}ois, S.},
  \bibinfo{year}{2025}.
\newblock \bibinfo{title}{Micromechanics-based variational phase-field modeling
  of fatigue fracture}.
\newblock \bibinfo{journal}{Journal of the Mechanics and Physics of Solids}
  \bibinfo{volume}{194}, \bibinfo{pages}{105932}.
\bibitem[{Seiler et~al.(2020)Seiler, Linse, Hantschke and
  K{\"a}stner}]{seiler2020efficient}
\bibinfo{author}{Seiler, M.}, \bibinfo{author}{Linse, T.},
  \bibinfo{author}{Hantschke, P.}, \bibinfo{author}{K{\"a}stner, M.},
  \bibinfo{year}{2020}.
\newblock \bibinfo{title}{An efficient phase-field model for fatigue fracture
  in ductile materials}.
\newblock \bibinfo{journal}{Engineering Fracture Mechanics}
  \bibinfo{volume}{224}, \bibinfo{pages}{106807}.
\bibitem[{Seleš et~al.(2021)Seleš, Aldakheel, Tonković, Sorić and
  Wriggers}]{Seles2021}
\bibinfo{author}{Seleš, K.}, \bibinfo{author}{Aldakheel, F.},
  \bibinfo{author}{Tonković, Z.}, \bibinfo{author}{Sorić, J.},
  \bibinfo{author}{Wriggers, P.}, \bibinfo{year}{2021}.
\newblock \bibinfo{title}{A general phase-field model for fatigue failure in
  brittle and ductile solids}.
\newblock \bibinfo{journal}{Computational Mechanics} \bibinfo{volume}{67}.
\bibitem[{Sheafi and Tanner(2017)}]{Sheafi2017}
\bibinfo{author}{Sheafi, E.M.}, \bibinfo{author}{Tanner, K.E.},
  \bibinfo{year}{2017}.
\newblock \bibinfo{title}{Effects of specimen variables and stress amplitude on
  the s-n analysis of two pmma based bone cements}.
\newblock \bibinfo{journal}{International Journal of Fatigue}
  \bibinfo{volume}{105}, \bibinfo{pages}{119--127}.
\bibitem[{Sheafi and Tanner(2019)}]{Sheafi2019}
\bibinfo{author}{Sheafi, E.M.}, \bibinfo{author}{Tanner, K.E.},
  \bibinfo{year}{2019}.
\newblock \bibinfo{title}{Relationship between fatigue parameters and fatigue
  crack growth in pmma bone cement}.
\newblock \bibinfo{journal}{International Journal of Fatigue}
  \bibinfo{volume}{120}, \bibinfo{pages}{319--328}.
\bibitem[{Shirani and H{\"a}rkeg{\aa}rd(2012)}]{Shirani2012}
\bibinfo{author}{Shirani, M.}, \bibinfo{author}{H{\"a}rkeg{\aa}rd, G.},
  \bibinfo{year}{2012}.
\newblock \bibinfo{title}{Damage tolerant design of cast components based on
  defects detected by {3D} {X}-ray computed tomography}.
\newblock \bibinfo{journal}{International Journal of Fatigue}
  \bibinfo{volume}{41}, \bibinfo{pages}{188--198}.
\bibitem[{Simo and Ju(1989)}]{simo1989strain}
\bibinfo{author}{Simo, J.}, \bibinfo{author}{Ju, J.}, \bibinfo{year}{1989}.
\newblock \bibinfo{title}{Strain-and stress-based continuum damage models—i.
  formulation}.
\newblock \bibinfo{journal}{Mathematical and computer modelling}
  \bibinfo{volume}{12}, \bibinfo{pages}{378}.
\bibitem[{Simoes et~al.(2022)Simoes, Braithwaite, Makaya and
  Mart{\'\i}nez-Pa{\~n}eda}]{simoes2022modelling}
\bibinfo{author}{Simoes, M.}, \bibinfo{author}{Braithwaite, C.},
  \bibinfo{author}{Makaya, A.}, \bibinfo{author}{Mart{\'\i}nez-Pa{\~n}eda, E.},
  \bibinfo{year}{2022}.
\newblock \bibinfo{title}{Modelling fatigue crack growth in shape memory
  alloys}.
\newblock \bibinfo{journal}{Fatigue \& Fracture of Engineering Materials \&
  Structures} \bibinfo{volume}{45}, \bibinfo{pages}{1243--1257}.
\bibitem[{Simoes and Martínez-Pañeda(2021)}]{Simoes2021}
\bibinfo{author}{Simoes, M.}, \bibinfo{author}{Martínez-Pañeda, E.},
  \bibinfo{year}{2021}.
\newblock \bibinfo{title}{Phase field modelling of fracture and fatigue in
  shape memory alloys}.
\newblock \bibinfo{journal}{Computer Methods in Applied Mechanics and
  Engineering} \bibinfo{volume}{373}, \bibinfo{pages}{113504}.
\bibitem[{Smith et~al.(1970)Smith, Watson and Topper}]{Smith1970}
\bibinfo{author}{Smith, K.N.}, \bibinfo{author}{Watson, P.},
  \bibinfo{author}{Topper, T.H.}, \bibinfo{year}{1970}.
\newblock \bibinfo{title}{Stress- strain function for the fatigue of metals}.
\newblock \bibinfo{journal}{Journal of Material, ASTM} \bibinfo{volume}{5},
  \bibinfo{pages}{767--778}.
\bibitem[{Stinville et~al.(2022)Stinville, Charpagne, Cervellon, Hemery, Wang,
  Callahan, Valle and Pollock}]{stinville2022origins}
\bibinfo{author}{Stinville, J.}, \bibinfo{author}{Charpagne, M.},
  \bibinfo{author}{Cervellon, A.}, \bibinfo{author}{Hemery, S.},
  \bibinfo{author}{Wang, F.}, \bibinfo{author}{Callahan, P.},
  \bibinfo{author}{Valle, V.}, \bibinfo{author}{Pollock, T.},
  \bibinfo{year}{2022}.
\newblock \bibinfo{title}{On the origins of fatigue strength in crystalline
  metallic materials}.
\newblock \bibinfo{journal}{Science} \bibinfo{volume}{377},
  \bibinfo{pages}{1065--1071}.
\bibitem[{Sun et~al.(2024)Sun, Gong, Ni and Yi}]{sun2024micromagnetic}
\bibinfo{author}{Sun, S.}, \bibinfo{author}{Gong, Q.}, \bibinfo{author}{Ni,
  Y.}, \bibinfo{author}{Yi, M.}, \bibinfo{year}{2024}.
\newblock \bibinfo{title}{A micromagnetic-mechanically coupled phase-field
  model for fracture and fatigue of magnetostrictive alloys}.
\newblock \bibinfo{journal}{Journal of the Mechanics and Physics of Solids}
  \bibinfo{volume}{191}, \bibinfo{pages}{105767}.
\bibitem[{Suresh(1998)}]{Suresh1998}
\bibinfo{author}{Suresh, S.}, \bibinfo{year}{1998}.
\newblock \bibinfo{title}{Fatigue of Materials}.
\newblock \bibinfo{edition}{2nd} ed., \bibinfo{publisher}{Cambridge University
  Press}.
\bibitem[{Tada et~al.(1973)Tada, Paris and Irwin}]{Tada1973}
\bibinfo{author}{Tada, H.}, \bibinfo{author}{Paris, P.C.},
  \bibinfo{author}{Irwin, G.R.}, \bibinfo{year}{1973}.
\newblock \bibinfo{title}{The Stress Analysis of Cracks Handbook}.
\newblock \bibinfo{publisher}{Del Research Corporation}.
\bibitem[{Tan et~al.(2022)Tan, He, Li and Kang}]{tan2022phase}
\bibinfo{author}{Tan, Y.}, \bibinfo{author}{He, Y.}, \bibinfo{author}{Li, X.},
  \bibinfo{author}{Kang, G.}, \bibinfo{year}{2022}.
\newblock \bibinfo{title}{A phase field model for fatigue fracture in
  piezoelectric solids: A residual controlled staggered scheme}.
\newblock \bibinfo{journal}{Computer Methods in Applied Mechanics and
  Engineering} \bibinfo{volume}{399}, \bibinfo{pages}{115459}.
\bibitem[{Tang et~al.(2025)Tang, Wang, Sun, Zhou and
  Yi}]{tang2025macroscopically}
\bibinfo{author}{Tang, W.}, \bibinfo{author}{Wang, L.}, \bibinfo{author}{Sun,
  S.}, \bibinfo{author}{Zhou, L.}, \bibinfo{author}{Yi, M.},
  \bibinfo{year}{2025}.
\newblock \bibinfo{title}{Macroscopically modeling fatigue life of additively
  manufactured metals: Pore-defect informed phase-field model}.
\newblock \bibinfo{journal}{Journal of the Mechanics and Physics of Solids}
  \bibinfo{volume}{196}, \bibinfo{pages}{106008}.
\bibitem[{Tanné et~al.(2018)Tanné, Li, Bourdin, Marigo and
  Maurini}]{Tanne2018}
\bibinfo{author}{Tanné, E.}, \bibinfo{author}{Li, T.},
  \bibinfo{author}{Bourdin, B.}, \bibinfo{author}{Marigo, J.J.},
  \bibinfo{author}{Maurini, C.}, \bibinfo{year}{2018}.
\newblock \bibinfo{title}{Crack nucleation in variational phase-field models of
  brittle fracture}.
\newblock \bibinfo{journal}{Journal of the Mechanics and Physics of Solids}
  \bibinfo{volume}{110}, \bibinfo{pages}{80--99}.
\bibitem[{Turon et~al.(2007)Turon, Davila, Camanho and
  Costa}]{turon2007engineering}
\bibinfo{author}{Turon, A.}, \bibinfo{author}{Davila, C.G.},
  \bibinfo{author}{Camanho, P.P.}, \bibinfo{author}{Costa, J.},
  \bibinfo{year}{2007}.
\newblock \bibinfo{title}{An engineering solution for mesh size effects in the
  simulation of delamination using cohesive zone models}.
\newblock \bibinfo{journal}{Engineering fracture mechanics}
  \bibinfo{volume}{74}, \bibinfo{pages}{1665--1682}.
\bibitem[{Ulloa et~al.(2021)Ulloa, Wambacq, Alessi, Degrande and
  Fran{\c{c}}ois}]{ulloa2021phase}
\bibinfo{author}{Ulloa, J.}, \bibinfo{author}{Wambacq, J.},
  \bibinfo{author}{Alessi, R.}, \bibinfo{author}{Degrande, G.},
  \bibinfo{author}{Fran{\c{c}}ois, S.}, \bibinfo{year}{2021}.
\newblock \bibinfo{title}{Phase-field modeling of fatigue coupled to cyclic
  plasticity in an energetic formulation}.
\newblock \bibinfo{journal}{Computer Methods in Applied Mechanics and
  Engineering} \bibinfo{volume}{373}, \bibinfo{pages}{113473}.
\bibitem[{Vieira et~al.(2008)Vieira, Andrade~Jr. and Herrmann}]{Vieira2008}
\bibinfo{author}{Vieira, A.P.}, \bibinfo{author}{Andrade~Jr., J.S.},
  \bibinfo{author}{Herrmann, H.J.}, \bibinfo{year}{2008}.
\newblock \bibinfo{title}{Subcritical crack growth: The microscopic origin of
  paris’ law}.
\newblock \bibinfo{journal}{Physical review letters} \bibinfo{volume}{100},
  \bibinfo{pages}{195503}.
\bibitem[{Walker(1970)}]{Walker1970}
\bibinfo{author}{Walker, K.}, \bibinfo{year}{1970}.
\newblock \bibinfo{title}{The effect of stress ratio during crack propagation
  and fatigue for 2024-t3 and 7075-t6 aluminum, effects of environment and
  complex load history on fatigue life}.
\newblock \bibinfo{journal}{ASTM STP 462} .
\bibitem[{Waseem et~al.(2024)Waseem, Erdogan and
  Yal{\c{c}}inkaya}]{waseem2024phase}
\bibinfo{author}{Waseem, S.}, \bibinfo{author}{Erdogan, C.},
  \bibinfo{author}{Yal{\c{c}}inkaya, T.}, \bibinfo{year}{2024}.
\newblock \bibinfo{title}{Phase field modeling of fatigue crack growth
  retardation under single cycle overloads}.
\newblock \bibinfo{journal}{International Journal of Fatigue}
  \bibinfo{volume}{179}, \bibinfo{pages}{108064}.
\bibitem[{Williams(1957)}]{Williams1957}
\bibinfo{author}{Williams, M.L.}, \bibinfo{year}{1957}.
\newblock \bibinfo{title}{{On the stress distribution at the base of a
  stationary crack}}.
\newblock \bibinfo{journal}{Journal of Applied Mechanics} \bibinfo{volume}{24},
  \bibinfo{pages}{109--114}.
\bibitem[{Wisnom(2027)}]{wisnom2027introduction}
\bibinfo{author}{Wisnom, M.R.}, \bibinfo{year}{2027}.
\newblock \bibinfo{title}{Introduction to fatigue}, in:
  \bibinfo{booktitle}{Failure Mechanisms in Composites}.
  \bibinfo{publisher}{CRC Press}, pp. \bibinfo{pages}{244--259}.
\bibitem[{Wu et~al.(2020)Wu, Huang and Nguyen}]{Wu2020d}
\bibinfo{author}{Wu, J.Y.}, \bibinfo{author}{Huang, Y.},
  \bibinfo{author}{Nguyen, V.P.}, \bibinfo{year}{2020}.
\newblock \bibinfo{title}{On the bfgs monolithic algorithm for the unified
  phase field damage theory}.
\newblock \bibinfo{journal}{Computer Methods in Applied Mechanics and
  Engineering} \bibinfo{volume}{360}, \bibinfo{pages}{112704}.
\bibitem[{Wöhler(1870)}]{Wohler1870}
\bibinfo{author}{Wöhler, A.}, \bibinfo{year}{1870}.
\newblock \bibinfo{title}{Über die festigkeitsversuche mit eisen und stahl}.
\newblock \bibinfo{publisher}{Ernst \& Korn}.

\end{thebibliography}


\end{document}